\documentclass[twocolumn,preprintnumbers,amsmath,amssymb,superscriptaddress,nofootinbib,longbibliography, prb]{revtex4-2}
\pdfoutput=1
\usepackage[utf8]{inputenc}
\usepackage[english]{babel}
\usepackage[T1]{fontenc}
\usepackage{amsmath,amssymb}
\usepackage{bm}
\usepackage{graphicx}
\usepackage{xcolor}
\usepackage{array}
\usepackage{float}
\usepackage{comment}
\usepackage{hyperref}
\usepackage{cleveref}
\usepackage[normalem]{ulem}
\hypersetup{colorlinks=true,linktoc=all,linkcolor=blue,breaklinks=true,citecolor=blue,urlcolor=blue}
\usepackage{orcidlink}

\usepackage{soul}
\newcommand{\Tab}{\mathcal{T}}
\newcommand{\dd}{\mathrm{d}}

\begin{document}

\title{Thermodynamic uncertainty relations for heat currents in coherent conductors}

\author{Matteo Acciai~\orcidlink{0000-0001-9739-9289}}
\affiliation{The Abdus Salam International Centre for Theoretical Physics, Strada Costiera 11, 34151 Trieste, Italy}
\author{Nahual Sobrino~\orcidlink{0000-0001-5704-693X}}
\affiliation{The Abdus Salam International Centre for Theoretical Physics, Strada Costiera 11, 34151 Trieste, Italy}

\begin{abstract}
We derive a thermodynamic uncertainty relation for the heat currents of fermionic coherent conductors involving only the average currents, their noise and the rate of entropy production. For time-reversal-symmetric conductors, we prove that every reservoir that emits heat, $Q_\alpha$, satisfies $\mathcal{R}_\alpha\equiv S_{Q_\alpha}\sigma/(2Q_\alpha^2)\ge c_\star$, where $S_{Q_\alpha}$ is the heat-current noise, $\sigma$ the rate of entropy production, and $c_\star\simeq0.932$ a universal constant. The inequality is tight and restricts violations of the classical relation to less than $7\%$. When time-reversal symmetry is broken, $\mathcal{R}_\alpha$ is bounded by a function of the directional asymmetry of the transmission probabilities, which decreases from $c_\star$ to $c\simeq0.344$ for fully chiral transport. Together with previously known bounds for heat engines, our results establish that the output of any useful time-reversal-symmetric thermoelectric machine obeys a thermodynamic uncertainty relation with the same universal constant $c_\star$.
\end{abstract}

\maketitle

\section{Introduction}
\label{sec:intro}
In a nonequilibrium steady state, the fluctuations of a current cannot be suppressed without dissipation, and the more precise the current, the larger the entropy production rate. Thermodynamic uncertainty relations (TURs) turn this intuition into a precise quantitative statement~\cite{Barato2015Apr,Gingrich2016Mar,Horowitz2020Jan}. For a classical Markov process, the noise $S_{\mathcal J}$ of any steady-state current $\mathcal J$ and the total rate of entropy production $\sigma$ obey $S_{\mathcal J}\sigma/\mathcal J^2\ge2k_{\rm B}$. This inequality limits the performance of steady-state thermal machines~\cite{Pietzonka2018May} and enables one to infer dissipation from current statistics~\cite{Gingrich2017Apr,Seifert2019Mar}. Since its discovery, the TUR has been tightened and generalized well beyond its original setting, for instance, to finite observation times, to systems with broken time-reversal symmetry (TRS), and to interacting many-body systems~\cite{Polettini2016Nov,Pietzonka2017Jul,Proesmans2019May,Koyuk2022Nov}, and the constraints on current precision have also been related to fluctuation-response and kinetic bounds~\cite{Dechant2020Mar,Falasco2020May,Vo2022Sep,Dechant2026May}. In quantum systems, coherence and exchange statistics modify the current fluctuations, and the classical relation can be violated~\cite{Agarwalla2018october,Liu2021Mar,Almanza2025Oct}, as recently experimentally confirmed in a superconducting quantum thermal machine~\cite{Sundelin2026Sep}. Which constraints remain valid in generic quantum systems is a central question of quantum thermodynamics~\cite{Binder2018,Strasberg2024Aug,Campbell2026Jan}. TURs valid for quantum systems have been derived along several routes, including linear response and fluctuation theorems~\cite{Macieszczak2018Sep,Timpanaro2019Aug,Hegde2026Mar}, general descriptions of open quantum dynamics~\cite{Guarnieri2019Oct,Hasegawa2021Jan,VanVu2023Feb,Salazar2024Jan}, and in specific settings such as systems under measurement and feedback~\cite{Potts2019Nov,Honma2026Feb}, driven heat engines~\cite{Miller2021May}, and superconducting systems~\cite{Taddei2023Sep,Ohnmacht2025Mar,Mayo2026Mar,Sobrino2026May,Ohnmacht2025Dec,Vidal2026Jun}.

Coherent conductors expose particularly clearly why the classical TUR does not admit a single universal quantum correction. In the Landauer-B\"uttiker description~\cite{Buttiker1992Nov,Blanter2000Sep,Nazarov2009May}, elastic transport is encoded in energy-dependent transmission probabilities, while current fluctuations carry signatures of exchange statistics~\cite{Buttiker1992Nov,Landauer1998Apr,Blanter2000Sep}. For fermions, Pauli blocking can suppress the noise below the classical benchmark~\cite{Brandner2018Mar,Potanina2021Apr,Gerry2022Apr,Timpanaro2023Mar,timpanaro2025quantum,Vidal2026May}, and the resulting bounds depend on the carrier statistics, the transported observable, the terminal geometry, and the behavior under time reversal~\cite{Proesmans2019May,Brandner2018Mar}. Recently, a fermionic TUR that holds for multiterminal coherent conductors with no restriction on the operating regime was derived~\cite{brandner2025thermodynamic,Brandner2025Oct}. Under the additional restriction of heat-engine operation, a stronger charge-current bound with a nonzero asymptotic Fano-factor floor was obtained~\cite{Sobrino2026July}, which tightens the efficiency bounds that TURs imply for thermoelectric heat engines. Other constraints on the noise of coherent conductors are also known, such as bounds on the shot noise in the absence of average currents~\cite{Eriksson2021Sep,Tesser2023Feb}, fluctuation-dissipation bounds out of equilibrium~\cite{Tesser2024May,Tesser2026Mar,Pan2026Jan}, and relations between the entropy production and its fluctuations~\cite{Acciai2024Feb}.

Heat currents, such as the cooling power of a refrigerator or the heat that an engine extracts from its hot reservoir, are the natural observables of thermal machines, whose efficiency and coefficient of performance are ratios of heat currents and power~\cite{Pekola2021Oct,Arrachea2023Jan,Cangemi2024Oct}. A TUR for a heat current would therefore limit how steadily a machine can deliver or absorb heat at a given dissipation, complementing the trade-off between power, efficiency, and constancy of steady-state engines~\cite{Pietzonka2018May}. The validity of the TUR for heat currents has been examined in quantum thermal transport~\cite{Saryal2019Oct}. In linear response, bounds on the fluctuations of heat currents have been derived for heat engines and refrigerators~\cite{Saryal2021Nov,Mohanta2022Mar}, also with broken TRS~\cite{Saryal2022Feb,Zhang2026Oct}. Beyond linear response, scattering-theory uncertainty relations for generic weighted currents, including heat currents, have been established~\cite{Palmqvist2025Jul,Tesser2026Jul}, but they rely on thermodynamic, kinetic~\cite{DiTerlizzi2018Dec,Vo2022Sep,Prech2023Jun,Prech2025Jan,Palmqvist2025Oct,Blasi2025May}, or combined costs that retain information about the scattering process, such as activities, reflection properties, transport bandwidths, or energy-resolved event statistics. Moreover, heat currents differ from charge currents in two ways that make a heat-current TUR nontrivial. First, each electron contributes its energy measured from the electrochemical potential of the reservoir, which can have either sign, so electrons flowing in the same direction can carry heat of opposite signs, and a heat current can vanish while particles flow and entropy is produced. Second, heat is not conserved, so the reservoir that emits heat and the one that absorbs it are not equivalent. Here we ask whether a heat current in fermionic coherent conductors obeys a closed TUR involving only that current, its noise, and the total entropy-production rate, with no device-dependent parameter, for which reservoirs and working modes it holds, and how it changes when TRS is broken.

\begin{figure}[t]
	\centering
	\includegraphics[width=\linewidth]{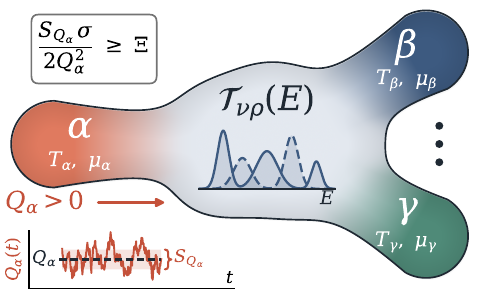}
	\caption{Reservoirs at given temperatures and chemical potentials exchange electrons through an arbitrary coherent conductor, characterized by its energy-dependent transmissions $\mathcal T_{\nu\rho}(E)$. The selected reservoir $\alpha$ emits heat, $Q_\alpha>0$, and the associated TUR ratio is bounded by the constant $\Xi=c_\star\simeq0.932$ for time-reversal-symmetric conductors, Eq.~\eqref{eq:final_QTUR_multi}, and at least $\Xi=c\simeq0.344$ when time-reversal symmetry is broken, Eq.~\eqref{eq:final_QTUR_broken}.}
	\label{fig:setup}
\end{figure}

To address this question, we consider normal electronic conductors described by scattering theory, with thermal reservoirs and unitary scattering matrices of arbitrary energy dependence, see Fig.~\ref{fig:setup}. We find that every heat-emitting reservoir obeys a TUR of the classical form, but with a universal prefactor smaller than one, which limits the quantum advantage over the classical relation and is reduced when TRS is broken. For the heat-absorbing reservoir of a two-terminal machine, the answer depends on the working mode: the bound holds in a refrigerator, but not in a heat engine. Table~\ref{tab:summary} summarizes the bounds.
Our results, combined with the earlier Ref.~\cite{Sobrino2026July}, show that the output of \emph{useful} machines under TRS has a limited precision obeying a classical-like TUR with a small advantage.

The paper is organized as follows. In Sec.~\ref{sec:framework} we introduce the scattering description of the main quantities and variables on which the proofs rest. Section~\ref{sec:fermionic_heat} develops the heat current TUR for any emitting terminal in an arbitrary multiterminal system with or without TRS, and the heat-absorbing TUR for two-terminal systems. Section~\ref{sec:conclusion} summarizes our results and the conclusions.  The single-energy working-mode analysis is detailed in Appendix~\ref{app:single_energy},  the scattering matrices of the sampled conductors are described in Appendix~\ref{app:sampling}, the bound at a fixed number of terminals is proven in Appendix~\ref{app:cM}, while the bound for the heat absorbed by the hot reservoir of a refrigerator is proven in Appendix~\ref{app:absorbing}.

\section{Theoretical framework}
\label{sec:framework}

We consider an arbitrary noninteracting coherent electronic conductor in the steady state, connected to $M\ge2$ reservoirs, labeled by $\alpha=1,\ldots,M$. Each reservoir is in local thermal equilibrium at temperature $T_\alpha>0$ and chemical potential $\mu_\alpha$, and is characterized by the Fermi function
\begin{equation}
	f_\alpha(E)=\frac{1}{e^{a_\alpha(E)}+1},\qquad
	a_\alpha(E)=\frac{E-\mu_\alpha}{k_{\rm B}T_\alpha}.
\end{equation}
The dimensionless variable $a_\alpha(E)$ is the entropy change of reservoir $\alpha$ when it absorbs one electron at energy $E$. In the remainder of this work we set $k_{\rm B}=1$.

Transport across the conductor is elastic, so electrons are exchanged between the reservoirs at fixed energy. The heat current flowing out of reservoir $\alpha$ takes the Landauer-B\"uttiker form~\cite{Blanter2000Sep} (here and below we leave the energy argument implicit inside energy integrals and in relations that hold at every energy)
\begin{equation}
	Q_\alpha=\int \frac{\dd E}{h}(E-\mu_\alpha)
	\sum_{\beta\neq\alpha}\Tab_{\alpha\beta}
	g_I^{\alpha\beta},
	\label{eq:currents_kernel_form}
\end{equation}
where $g_I^{\alpha\beta}(E)\equiv f_\alpha(E)-f_\beta(E)$, and  $\Tab_{\alpha\beta}(E)$ is the total transmission probability for an electron of energy $E$ to be transmitted from lead $\beta$ to lead $\alpha$. With our sign convention, a positive current flows from the reservoir into the conductor. 
At the microscopic level, the conductor is fully characterized by its unitary scattering matrix, whose blocks $\bm{s}_{\alpha\beta}(E)$ collect the amplitudes for the scattering processes from the transport channels to those of lead $\beta$ and those of lead $\alpha$. The transmission matrices $\bm{T}_{\alpha\beta}(E)=\bm{s}_{\alpha\beta}(E)\bm{s}_{\alpha\beta}^\dagger(E)$ are positive semidefinite and determine the transmission probabilities in Eq.~\eqref{eq:currents_kernel_form} via $\Tab_{\alpha\beta}(E)=\mathrm{tr}[\bm{T}_{\alpha\beta}(E)]$. Two structural consequences of this description play a central role in what follows. First, unitarity implies the current-conservation sum rules
\begin{equation}
	\sum_\beta \Tab_{\alpha\beta}(E)=\sum_\beta \Tab_{\beta\alpha}(E)=N_\alpha,
	\label{eq:sumrules}
\end{equation}
with $N_\alpha$ the number of open channels in lead $\alpha$. Additionally, in the presence of TRS, the reciprocity relation $\Tab_{\alpha\beta}(E)=\Tab_{\beta\alpha}(E)$ is satisfied. 

The rate of entropy production  is the sum of the reservoir entropy changes,
\begin{equation}
	\sigma=-\sum_\alpha\frac{Q_\alpha}{T_\alpha}\;\ge0.
	\label{eq:entropy_definition}
\end{equation}
We introduce for each pair of reservoirs the variables
\begin{subequations}
\begin{align}
	x_{\alpha\beta}(E)&=\frac{a_\beta(E)-a_\alpha(E)}{2},\\
	u_{\alpha\beta}(E)&=\frac{a_\alpha(E)+a_\beta(E)}{2},
\end{align}
\label{eq:x-u_def}
\end{subequations}
so that $a_\alpha=u_{\alpha\beta}-x_{\alpha\beta}$ and $a_\beta=u_{\alpha\beta}+x_{\alpha\beta}$.
When no confusion is possible we write the current kernel as a function of the pair variables,

\begin{align}
g_I^{\alpha\beta}=g_I(x_{\alpha\beta},u_{\alpha\beta})&=
\frac{\sinh x_{\alpha\beta}}
{\cosh x_{\alpha\beta}+\cosh u_{\alpha\beta}}.
\label{eq:gI}
\end{align}
The previous equation shows that $x_{\alpha\beta}g_I^{\alpha\beta}\ge0$ for every pair and energy.
Since $a_\beta-a_\alpha=2x_{\alpha\beta}$, the quantity $2x_{\alpha\beta}$ is the entropy produced when an electron of energy $E$ is transferred from $\alpha$ to $\beta$, i.e., the energy-resolved affinity driving this exchange.

The zero-frequency heat-current noise $S_{Q_\alpha}$ can be written as the sum of two non-negative terms, the thermal and shot contributions $S_{Q_\alpha}=S_{Q_\alpha}^{\rm th}+S_{Q_\alpha}^{\rm sh}$~\cite{Buttiker1992Nov,Blanter2000Sep}, where
\begin{subequations}
\begin{align}
	S_{Q_\alpha}^{\rm th}&=\int \frac{\dd E}{h}(E-\mu_\alpha)^2
	\sum_{\beta\neq\alpha}\Tab_{\alpha\beta}
	g_{S,\mathrm{th}}^{\alpha\beta},
	\label{eq:Sth_multi}\\
	S_{Q_\alpha}^{\rm sh}&=\frac{1}{2}\int \frac{\dd E}{h}(E-\mu_\alpha)^2
	\sum_{\beta\gamma}\mathrm{tr}\bigl[\bm{T}_{\alpha\beta}\bm{T}_{\alpha\gamma}\bigr] 	(g_I^{\beta\gamma})^2,
\end{align}
\end{subequations}
with
$g_{S,\mathrm{th}}^{\alpha\beta}(E)\equiv f_\alpha(E)[1-f_\alpha(E)]+f_\beta(E)[1-f_\beta(E)]$,
or equivalently, using the same notation as in Eq.~\eqref{eq:gI} 
\begin{align}
	g_{S,\mathrm{th}}^{\alpha\beta}=g_{S,\mathrm{th}}(x_{\alpha\beta},u_{\alpha\beta})&=
	\frac{1+\cosh x_{\alpha\beta}\cosh u_{\alpha\beta}}
	{(\cosh x_{\alpha\beta}+\cosh u_{\alpha\beta})^2}.
\end{align}

In the following we will characterize the heat current TUR through the dimensionless ratio
\begin{equation}
    \mathcal{R}_\alpha\equiv \frac{S_{Q_\alpha}\sigma}{2Q_\alpha^2},
\end{equation}
whose classical lower bound is unity.

\section{Heat-current TUR}
\label{sec:fermionic_heat}
 
 In the following, we derive multiterminal heat-current TURs valid for arbitrary coherent conductors, both with and without TRS. It is instructive to first address the single-energy-filter problem, which provides the key inequality we will use later for the generic transport problem.

\subsection{The single-energy filter}
\label{sec:single_energy_framework}
We consider a two-terminal setup where only the leads $\alpha$ and $\beta$ are connected, and transport occurs at a single energy $E_0$. In other words, all transmissions vanish except $\Tab_{\alpha\beta}$ of the chosen pair,  which is unity in a narrow energy range of width $w_0$ centered at $E_0$ and vanishes elsewhere. Having only two terminals, it is natural to label them as $H,C$, where $T_H>T_C$. We drop in this subsection the pair label of Eq.~\eqref{eq:x-u_def} and set $(x,u)\equiv(x_{HC},u_{HC})$.

\begin{figure*}[t]
	\centering
	\includegraphics[width=0.9\linewidth]{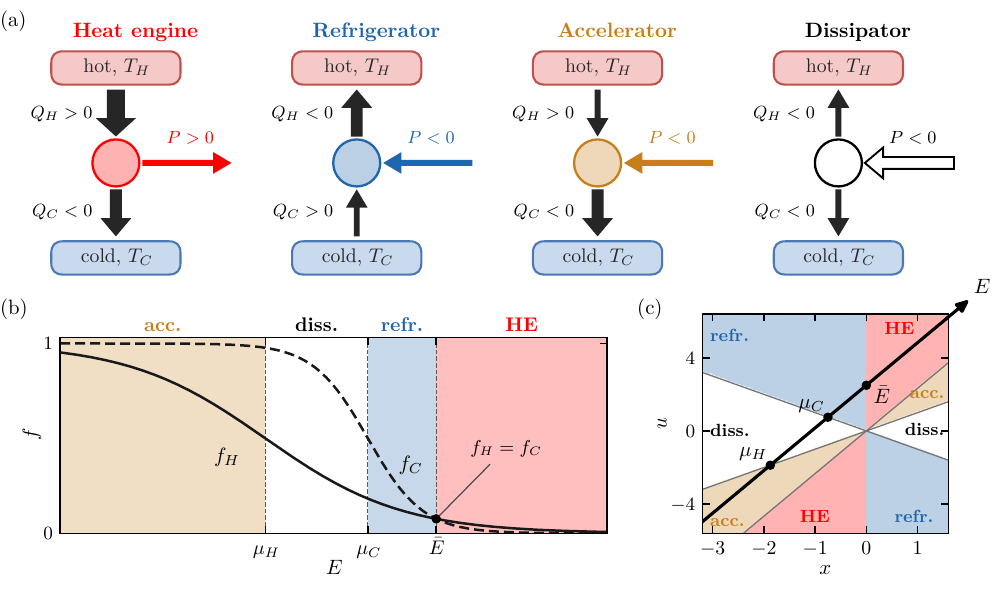}
	\caption{ Working modes of a two-terminal machine. (a) Heat currents and power in each mode, with heat leaving a reservoir counted as positive. (b) Single-energy sectors: a transmission restricted to a narrow energy range around $E$ sets the working mode. The sectors are bounded by $\mu_H$, $\mu_C$, and $\bar E=(\mu_C T_H-\mu_H T_C)/(T_H-T_C)$, where $f_H=f_C$. (c)~Single-energy sectors in the $(x,u)$ plane. As the energy $E$ changes, the variables $x$ and $u$ vary along the operating line $u=u^*+\tau x$, which crosses all sectors. The slope $\tau$ depends on the temperatures as $\tau=(T_H+T_C)/(T_H-T_C)> 1$. In the plots, $\mu_C>\mu_H$ and $T_C/T_H=0.4$.}
	\label{fig:modes}
\end{figure*}

The heat currents, entropy production, and heat noises in this limit read ($\alpha\in\{H,C\}$)
\begin{subequations}
\begin{align}
	\sigma&=\frac{2w_0}{h}x(E_0)g_I(x(E_0),u(E_0)),	\\
	Q_\alpha&=\frac{w_0}{h}(E_0-\mu_\alpha)g_I(x(E_0),u(E_0)),\\
	S_{Q_\alpha}&=\frac{w_0}{h}(E_0-\mu_\alpha)^2 g_{S,\mathrm{th}}(x(E_0),u(E_0)).
\end{align}
	\label{eq:single_energy_transport}
\end{subequations}
Using Eq.~\eqref{eq:single_energy_transport}, the TUR ratio for either terminal becomes
\begin{equation}
\mathcal{R}_\alpha=|x(E_0)|y(|x(E_0)|,u(E_0)),
	\label{eq:heat_ratio_filter}
\end{equation}
where
\begin{equation}
	y(z_1,z_2)\equiv
	\frac{g_{S,\mathrm{th}}(z_1,z_2)}{|g_I(z_1,z_2)|}.
	\label{eq:y_fermion}
\end{equation}
This function is even in $z_2$ and, for $z_1> 0$, 
\begin{equation}
	\frac{\partial y(z_1,z_2)}{\partial \cosh z_2}
	=\frac{\sinh z_1}{(\cosh z_2+\cosh z_1)^2}> 0,
	\label{eq:y_monotonic}
\end{equation}
so the single-energy TUR ratio in Eq.~\eqref{eq:heat_ratio_filter} grows with increasing $|u(E_0)|$. 
For a single-energy filter, the system operates at a well-defined point $(x(E_0),u(E_0))$ in the $(x,u)$ plane, which can be divided into regions corresponding to different working modes, as represented in Fig.~\ref{fig:modes}(a,c) and discussed in more detail in App.~\ref{app:single_energy}. Depending on the working mode, the TUR ratio behaves very differently.

The regions with $|u|\ge |x|$ include the useful working modes (heat engine and refrigerator), as well as the accelerator mode, where the natural heat flow from hot to cold is accelerated by consuming power. In these regions, the function $y$ in Eq.~\eqref{eq:heat_ratio_filter} is constrained by
\begin{subequations}
\label{eq:bound_EF}
\begin{gather}
	y_{\rm EF}^{\min}(|x(E_0)|)
	\le y(|x(E_0)|,u(E_0))
	\le \coth |x(E_0)|,\\
	y_{\rm EF}^{\min}(z)\equiv\frac{1+\cosh^2z}{\sinh(2z)}.
\end{gather}
\end{subequations}
The lower envelope is reached at the sector boundary $|u(E_0)|=|x(E_0)|$, where either of $a_\alpha(E_0)$ vanishes, while the upper bound is approached as $|u(E_0)|\to\infty$.
Considering the lower envelope, we conclude that the TUR ratio is therefore bounded from below by $zy_{\rm EF}^{\min}(z)$, with $z=|x(E_0)|$. Minimizing this product over all possible energy-filter positions $E_0$ in the sector defines the constant
\begin{equation}
	\begin{split}
	c_\star&=\min_{z>0}\bigl[z\,y_{\rm EF}^{\min}(z)\bigr]\approx 0.9322,
	\end{split}
	\label{eq:cstar}
\end{equation}
attained at $z_\star\approx1.0051$, or equivalently $1/y_{\rm EF}^{\min}(z)\le z/c_\star$ for all $z>0$.
Combining Eqs.~\eqref{eq:heat_ratio_filter}, \eqref{eq:bound_EF}, and~\eqref{eq:cstar},
\begin{equation}
	\mathcal{R}_\alpha \ge\ |x(E_0)|y_{\rm EF}^{\min}(|x(E_0)|)
	\ \ge\ c_\star.
	\label{eq:heat_TUR_single}
\end{equation}

In the dissipator sector, corresponding to $|u(E_0)|<|x(E_0)|$, we have instead
\begin{equation}
	\frac{1}{\sinh|x(E_0)|}\!
	\le y(|x(E_0)|,u(E_0))
	< y_{\rm EF}^{\min}(|x(E_0)|).
	\label{eq:bound_EF_dissipator}
\end{equation}
Here, the lower limit ($u(E_0)=0$) leads to the bound of Ref.~\cite{brandner2025thermodynamic} for the heat current, which is recovered by minimizing $y(|x(E_0)|,u(E_0))$ over $u(E_0)$ without any sector constraint.
Starting from Eq.~\eqref{eq:bound_EF_dissipator}, we conclude that the TUR ratio would be bounded by
\begin{equation}
	c_\star^{\text{diss}}
	=\inf_{z>0}\left[\frac{z}{\sinh z}\right]=0
	\label{eq:cstar_diss}
\end{equation}
which is completely uninformative. Because the energy filter is an admissible transmission function, this construction rules out any strictly positive constant lower bound on $S_{Q_\alpha}\sigma/(2Q_\alpha^2)$ over the dissipator sector. This means that it is possible, in general, to find configurations where the heat current precision $Q_\alpha^2/S_{Q_\alpha}$ becomes arbitrarily large without the need to increase the dissipation cost $\sigma$.

Since the classical lower bound on the TUR ratio is unity, Eq.~\eqref{eq:heat_TUR_single} shows that the classical TUR can be violated by at most $1-c_\star\simeq6.8\%$. This is exactly the maximal violation allowed for the charge current $I$ of a coherent heat engine~\cite{Sobrino2026July}, and the coincidence has a simple origin. At a single energy, the quantity that each electron carries, $E_0-\mu_\alpha$ for the heat current and the charge $e$ for $I$, enters the mean current linearly and the noise quadratically, so it cancels in the TUR ratio. The charge-current ratio $S_I\sigma/(2I^2)$, with $S_I$ the charge-current noise, is therefore also given by the right-hand side of Eq.~\eqref{eq:heat_ratio_filter}. Heat-engine operation restricts $(x(E_0),u(E_0))$ to a subregion of $|u|\ge|x|$, where Eq.~\eqref{eq:bound_EF} applies, so the same constant $c_\star$ follows.

The bound~\eqref{eq:heat_TUR_single} holds for either terminal heat current, irrespective of its sign, whenever the connected pair operates in a useful working mode or as an accelerator. This feature is however specific to the single-energy filter, because an arbitrary transmission function may sample both sides of the single-energy sector boundaries. Indeed, as the energy $E$ changes, the variables $x(E)$ and $u(E)$ follow the black line in Fig.~\ref{fig:modes}(c) that crosses all sectors.
To extend the energy-resolved result to the general situation, in the following subsection we consider a reservoir with $Q_\alpha>0$ and retain the positive spectral contributions to its mean heat current. Their sum bounds $Q_\alpha$ from above and can be related, through a Cauchy-Schwarz inequality, to the total heat-current noise and entropy production. 

\subsection{Time-reversal symmetric case}
\label{sec:heat_multi_trs}

We first consider a time-reversal-symmetric conductor with an arbitrary number of leads and channels and arbitrary energy-dependent transmissions, and a terminal satisfying $Q_\alpha>0$. The only consequence of TRS used in this section is the reciprocity of the total transmissions, $\Tab_{\alpha\beta}(E)=\Tab_{\beta\alpha}(E)$. Under this condition the entropy production decomposes over terminals as
\begin{equation}
	\sigma=\sum_\gamma A_\gamma,\qquad
	A_\gamma=\int \frac{\dd E}{h}\sum_{\beta\neq\gamma}
	\Tab_{\gamma\beta}x_{\gamma\beta}g_I^{\gamma\beta}\;\ge0,
	\label{eq:Aalpha}
\end{equation}
and for any fixed terminal $\alpha$, it satisfies~\cite{brandner2025thermodynamic}
\begin{equation}
	\sigma\ \ge\ 2A_\alpha.
	\label{eq:bound_entropy_multi}
\end{equation}

 For each lead $\beta\neq\alpha$ we define the set composed of energies such that the integrand of $Q_\alpha$ is positive
\begin{equation}
	\mathcal{P}_{\alpha\beta}=\bigl\{E:\
	(E-\mu_\alpha)g_I(x_{\alpha\beta},u_{\alpha\beta})>0\bigr\}.
	\label{eq:window_multi}
\end{equation}
On the complement of this set the heat-current integrand in Eq.~\eqref{eq:currents_kernel_form} only lowers $Q_\alpha$, so
\begin{equation}
	Q_\alpha\le\sum_{\beta\neq\alpha}
	\int_{\mathcal{P}_{\alpha\beta}}\frac{\dd E}{h}
	|E-\mu_\alpha|\Tab_{\alpha\beta}\bigl|g_I^{\alpha\beta}\bigr|.
	\label{eq:Q_bound_multi}
\end{equation}
For every energy $E\in\mathcal P_{\alpha\beta}$ the pair variables satisfy $|u_{\alpha\beta}(E)|>|x_{\alpha\beta}(E)|$. Indeed, $E-\mu_\alpha=T_\alpha(u_{\alpha\beta}-x_{\alpha\beta})$ and $g_I^{\alpha\beta}$ has the sign of $x_{\alpha\beta}$, so the condition that defines $\mathcal P_{\alpha\beta}$ in Eq.~\eqref{eq:window_multi} is equivalent to $x_{\alpha\beta}(u_{\alpha\beta}-x_{\alpha\beta})>0$, i.e., $x_{\alpha\beta}u_{\alpha\beta}>x_{\alpha\beta}^2$, and therefore $|u_{\alpha\beta}|>|x_{\alpha\beta}|$. The envelope \eqref{eq:bound_EF} therefore applies pointwise to every contribution in Eq.~\eqref{eq:Q_bound_multi},
\begin{equation}
	\frac{g_{S,\rm th}(x_{\alpha\beta},u_{\alpha\beta})}{|g_I(x_{\alpha\beta},u_{\alpha\beta})|}
	\ \ge\ y_{\rm EF}^{\min}\bigl(|x_{\alpha\beta}|\bigr).
	\label{eq:pointwise_multi}
\end{equation}

We now apply the Cauchy-Schwarz inequality to the sum over $\beta\neq\alpha$ and the integral over $E\in\mathcal P_{\alpha\beta}$ taken together, with
\begin{subequations}
\begin{align}
	g_1&=|E-\mu_\alpha|
	\sqrt{\Tab_{\alpha\beta}\bigl|g_I^{\alpha\beta}\bigr|\;
	y_{\rm EF}^{\min}(|x_{\alpha\beta}|)},\\
	g_2&=\sqrt{\Tab_{\alpha\beta}\bigl|g_I^{\alpha\beta}\bigr|
	\big/y_{\rm EF}^{\min}(|x_{\alpha\beta}|)}.
\end{align}
\end{subequations}
Since $g_1g_2=|E-\mu_\alpha|\Tab_{\alpha\beta}|g_I^{\alpha\beta}|$, Eq.~\eqref{eq:Q_bound_multi} gives $Q_\alpha\le\sum_{\beta\neq\alpha}\int_{\mathcal{P}_{\alpha\beta}}\frac{\dd E}{h}g_1g_2$, and hence, since $Q_\alpha>0$,
\begin{equation}
	Q_\alpha^2\le
	\Bigl(\sum_{\beta\neq\alpha}\!\int_{\mathcal{P}_{\alpha\beta}}\!\!\frac{\dd E}{h}g_1^2\Bigr)
	\Bigl(\sum_{\beta\neq\alpha}\!\int_{\mathcal{P}_{\alpha\beta}}\!\!\frac{\dd E}{h}g_2^2\Bigr).
	\label{eq:CS_multi}
\end{equation}
The two factors are bounded separately. For the first, the pointwise inequality \eqref{eq:pointwise_multi} gives $|g_I^{\alpha\beta}|y_{\rm EF}^{\min}\le g_{S,\rm th}^{\alpha\beta}$ on $\mathcal P_{\alpha\beta}$; extending the integration from $\mathcal{P}_{\alpha\beta}$ to all energies only adds non-negative terms, and the thermal noise bounds the full noise, $S_{Q_\alpha}\ge S_{Q_\alpha}^{\rm th}$, yielding
\begin{equation}
	\sum_{\beta\neq\alpha}\!\int_{\mathcal{P}_{\alpha\beta}}\!\!\frac{\dd E}{h}g_1^2
	\le S_{Q_\alpha}^{\rm th}
	\le S_{Q_\alpha}.
	\label{eq:f1_bound_multi}
\end{equation}
For the second, the inequality $1/y_{\rm EF}^{\min}(z)\le z/c_\star$, followed by extension to all energies and the definition \eqref{eq:Aalpha} together with the entropy bound \eqref{eq:bound_entropy_multi}, give
\begin{equation}
	\sum_{\beta\neq\alpha}\!\int_{\mathcal{P}_{\alpha\beta}}\!\!\frac{\dd E}{h}g_2^2
	\ \le\ \frac{A_\alpha}{c_\star}
	\ \le\ \frac{\sigma}{2c_\star}.
	\label{eq:f2_bound_multi}
\end{equation}
Inserting Eqs.~\eqref{eq:f1_bound_multi} and \eqref{eq:f2_bound_multi} into \eqref{eq:CS_multi}, we obtain our first central result,
\begin{equation}
\mathcal{R}_\alpha=\frac{S_{Q_\alpha}\sigma}{2Q_\alpha^2}\ \ge\ c_\star,
	\label{eq:final_QTUR_multi}
\end{equation}
for every heat-emitting terminal of a multiterminal fermionic conductor under TRS. Its structure matches the classical heat-current TUR, while the constant $c_\star<1$ allows the TUR ratio to fall below the classical value\footnote{For bosons, one finds instead the classical TUR $\mathcal{R}_\alpha\ge 1$, as shown in Refs.~\cite{Saryal2019Oct} and ~\cite{Palmqvist2025Jul}. With the notations of this work, it is proved by exploiting that the full bosonic noise is larger than its \emph{classical} component (instead of the thermal one), which fulfills the identity $g_{S,\mathrm{cl}}^{\alpha\beta}=\coth(x_{\alpha\beta})g_I^{\alpha\beta}$. The proof is then completed by exploiting the convexity of the hyperbolic cotangent, with no restriction on the integration domain.}. 

In a two-terminal device, Eq.~\eqref{eq:final_QTUR_multi} bounds $Q_H$ in the heat-engine and accelerator modes and $Q_C$ in the refrigerator mode. It does not constrain the dissipator mode, where both heat currents are negative, since in the energy-filter construction of Sec.~\ref{sec:single_energy_framework} we already showed that no strictly positive constant bound can hold uniformly in that sector. The heat-absorbing terminal of a useful working mode ($Q_H<0$ in a refrigerator, $Q_C<0$ in a heat engine) is not covered either, because the squaring step leading to Eq.~\eqref{eq:CS_multi} requires $Q_\alpha>0$. In Sec.~\ref{sec:absorbing} we find that the bound $c_\star$ extends to the hot terminal of every refrigerator, while the cold terminal of a heat engine obeys no bound with a universal prefactor.

\begin{figure*}[t]
	\centering
	\includegraphics[width=\linewidth]{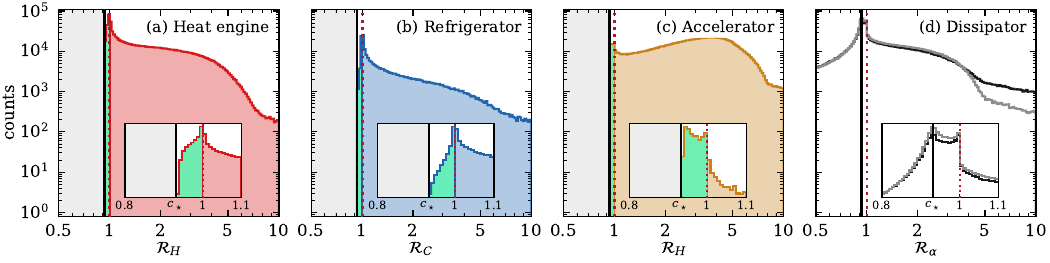}
	\caption{
	Histograms of the heat-current TUR ratio $\mathcal R_\alpha\equiv S_{Q_\alpha}\sigma/(2Q_\alpha^2)$ of randomly sampled two-terminal conductors, classified by working modes as depicted in Fig.~\ref{fig:modes}: (a) heat engine, (b) refrigerator/heat pump, (c) accelerator, and (d) dissipator. Panels (a)-(c) show the ratio of the \emph{positive} heat current, which obeys the bound \eqref{eq:final_QTUR_multi} given by $c_\star\simeq0.932$ (solid line). Panel (d) shows the ratios of both (negative) heat currents, to which the bound does not apply. In all panels, green regions highlight violations of the classical TUR. The transmission is the union of up to three unit boxcars centered at energies $E_i$ with widths $W_i$. Energies are in units of $k_{\rm B}T_C$: $T_H\in(1,10^2)\,T_C$, $\mu_H,\mu_C,E_i\in(-10,10)\,k_{\rm B}T_C$, and $W_i\in(10^{-9},10)\,k_{\rm B}T_C$, for $4\times10^6$ samples.}
	\label{fig3}
\end{figure*}

To illustrate the  transport bound, we randomly  sample
temperatures, chemical potentials, and the positions and widths of transmission functions composed as the union of (up to) three boxcars in a two-terminal geometry. Boxcar transmissions are natural candidates for approaching TUR bounds because they minimize current noise under broad classes of linear constraints~\cite{timpanaro2025quantum}. Figure~\ref{fig3} shows that the sampled ratios $S_{Q_\alpha}\sigma/(2Q_\alpha^2)$ remain above $c_\star$ whenever the corresponding heat current is positive: $Q_H$ for the heat-engine and accelerator samples (panels (a) and (c)) and $Q_C$ for the refrigerator samples (panel (b)). In the dissipator samples (panel (d)), the ratio can fall below $c_\star$, as allowed by Eq.~\eqref{eq:cstar_diss}.

Sufficient conditions for saturation of \eqref{eq:final_QTUR_multi} are that the transmission connects $\alpha$ to a single reservoir $\beta$ and selects transport energies where the selected reservoir is half filled, $f_\alpha\simeq1/2$, while the partner reservoir is nearly empty, $f_\beta\simeq0.12$, i.e.\ $x_{\alpha\beta},u_{\alpha\beta}\to z_\star$. The first condition places the transport on the boundary of the sector $|u_{\alpha\beta}|\ge|x_{\alpha\beta}|$. The second optimally balances the occupation difference, which sets the heat current against the entropy $2z_\star$ produced by each electron. So, for instance, saturation can be reached with the energy filter placed just above $\mu_\alpha$, where $a_\alpha\to0$, and with a bias such that $a_\beta=(\mu_\alpha-\mu_\beta)/T_\beta=2z_\star$. In a refrigerator, this corresponds to unit transmission in a narrow energy range just above $\mu_C$, with $\mu_C-\mu_H=2z_\star T_H$, as sketched in Fig.~\ref{fig:devices}(a).

\subsection{Broken time-reversal symmetry}
\label{sec:heat_multi_broken}
In the broken TRS case we replace Eq.~\eqref{eq:bound_entropy_multi} by an exact representation of the entropy production that follows from unitarity alone~\cite{Nenciu2007Mar,brandner2025thermodynamic,Palmqvist2025Jul},
\begin{equation}
	\sigma=\int \frac{\dd E}{h}\sum_{\beta\gamma}
	\Tab_{\beta\gamma}D(f_\beta,f_\gamma),
	\label{eq:sigma_D_identity}
\end{equation}
where
\begin{equation}
	D(p,q)=q\ln\frac{q}{p}+(1-q)\ln\frac{1-q}{1-p}\ \ge0
\end{equation}
is the binary relative entropy between the occupations $q$ and $p$.
Each integrand in Eq.~\eqref{eq:sigma_D_identity} is non-negative, so we can bound $\sigma$ by retaining only the terms that involve the selected terminal $\alpha$, at the energies of the sets $\mathcal P_{\alpha\beta}$ of Eq.~\eqref{eq:window_multi}, giving
\begin{equation}
	\sigma\ge\sum_{\beta\neq\alpha}\int_{\mathcal P_{\alpha\beta}} \frac{\dd E}{h}
	\bigl[\Tab_{\alpha\beta}D(f_\alpha,f_\beta)
	+\Tab_{\beta\alpha}D(f_\beta,f_\alpha)\bigr].
	\label{eq:sigma_subset}
\end{equation}
The first term accounts for the electrons entering $\alpha$ from $\beta$, the second for those leaving $\alpha$ towards $\beta$. In general, their relative weight is controlled by the asymmetry factor
\begin{equation}
	\Lambda_\alpha\equiv\ \sup_{\beta\neq\alpha,\ E}
	\frac{\Tab_{\alpha\beta}(E)}{\Tab_{\beta\alpha}(E)},
\end{equation}
where the ratio is taken as zero wherever $\Tab_{\alpha\beta}=0$ (to avoid the ill-defined expression $0/0$), and $\Lambda_\alpha=\infty$ if $\Tab_{\beta\alpha}$ vanishes at an energy where $\Tab_{\alpha\beta}$ does not, as in a chiral conductor.
By the sum rules, $\sum_{\beta\neq\alpha}\Tab_{\alpha\beta}=\sum_{\beta\neq\alpha}\Tab_{\beta\alpha}$ at every energy, so $\Lambda_\alpha\ge1$ whenever terminal $\alpha$ exchanges electrons with the others, which is guaranteed if $Q_\alpha\neq0$.
Using $\Tab_{\beta\alpha}\ge\Tab_{\alpha\beta}/\Lambda_\alpha$ in Eq.~\eqref{eq:sigma_subset},
\begin{equation}
	\sigma\ge\sum_{\beta\neq\alpha}\int_{\mathcal P_{\alpha\beta}} \frac{\dd E}{h}
	\Tab_{\alpha\beta}\Bigl[D(f_\alpha,f_\beta)
	+\frac{D(f_\beta,f_\alpha)}{\Lambda_\alpha}\Bigr].
	\label{eq:sigma_Lambda}
\end{equation}

To relate this to the heat current, we write the integrand of Eq.~\eqref{eq:Q_bound_multi} as $g_1g_2$, now with 
\begin{equation}
	g_1=|E-\mu_\alpha|\sqrt{\Tab_{\alpha\beta}\,g_{S,\rm th}^{\alpha\beta}},\qquad
	g_2=\frac{\sqrt{\Tab_{\alpha\beta}}\,|g_I^{\alpha\beta}|}{\sqrt{g_{S,\rm th}^{\alpha\beta}}}.
\end{equation}
The first factor is bounded by the noise exactly as in Eq.~\eqref{eq:f1_bound_multi}, and the Cauchy-Schwarz inequality gives
\begin{equation}
	Q_\alpha^2\le S_{Q_\alpha}\mathcal L_\alpha,\qquad
	\mathcal L_\alpha\equiv\sum_{\beta\neq\alpha}
	\int_{\mathcal P_{\alpha\beta}}\!\!\frac{\dd E}{h}
	\Tab_{\alpha\beta}
	\frac{\bigl(g_I^{\alpha\beta}\bigr)^2}
	{g_{S,\rm th}^{\alpha\beta}}.
	\label{eq:CS_KL_broken}
\end{equation}
It remains to bound $\mathcal L_\alpha$ by the entropy production \eqref{eq:sigma_Lambda}.
For that, we compare the integrands of Eqs.~\eqref{eq:CS_KL_broken} and~\eqref{eq:sigma_Lambda} on the sets $\mathcal P_{\alpha\beta}$.
Since $f_\alpha<1/2$ exactly when $E>\mu_\alpha$, the condition $(E-\mu_\alpha)g_I^{\alpha\beta}>0$ defining $\mathcal P_{\alpha\beta}$ reads $0<f_\beta<f_\alpha<1/2$ or $1/2<f_\alpha<f_\beta<1$. The particle-hole transformation $(f_\alpha,f_\beta)\to(1-f_\alpha,1-f_\beta)$ maps one case onto the other and does not change any quantity in the integrands, so it is sufficient to consider $0<f_\beta<f_\alpha<1/2$. We look for the largest number $c(\Lambda_\alpha)$ such that
\begin{equation}
	\frac{(f_\alpha-f_\beta)^2}{f_\alpha(1-f_\alpha)+f_\beta(1-f_\beta)}
	\ \le\ \frac{D(f_\alpha,f_\beta)+{\Lambda_\alpha^{-1}}D(f_\beta,f_\alpha)}{2{c(\Lambda_\alpha)}}
	\label{eq:D_pointwise_positive}
\end{equation}
throughout this domain, which gives
\begin{equation}
	\begin{split}
	{c(\Lambda_\alpha)}\equiv\inf_{0<f_\beta<f_\alpha<\frac{1}{2}} &\frac{f_\alpha(1-f_\alpha)+f_\beta(1-f_\beta)}{2(f_\alpha-f_\beta)^2}\\
	&\times\bigl[D(f_\alpha,f_\beta)+{\Lambda_\alpha^{-1}}D(f_\beta,f_\alpha)\bigr].
	\end{split}
	\label{eq:C_Lambda}
\end{equation}
 The restriction to the sets $\mathcal P_{\alpha\beta}$ is essential since the infimum over unconstrained occupations would vanish.
From Eqs.~\eqref{eq:sigma_Lambda} and~\eqref{eq:D_pointwise_positive} it follows that $\sigma\ge2  c(\Lambda_\alpha)\mathcal L_\alpha$, and inserting this into Eq.~\eqref{eq:CS_KL_broken},
\begin{equation}
    \mathcal R_\alpha\ge\ c(\Lambda_\alpha)\ge c(\infty)\equiv c\simeq 0.344,
	\qquad Q_\alpha>0.
	\label{eq:final_QTUR_broken}
\end{equation}

\begin{figure*}[t]
	\centering
	\includegraphics[width=\linewidth]{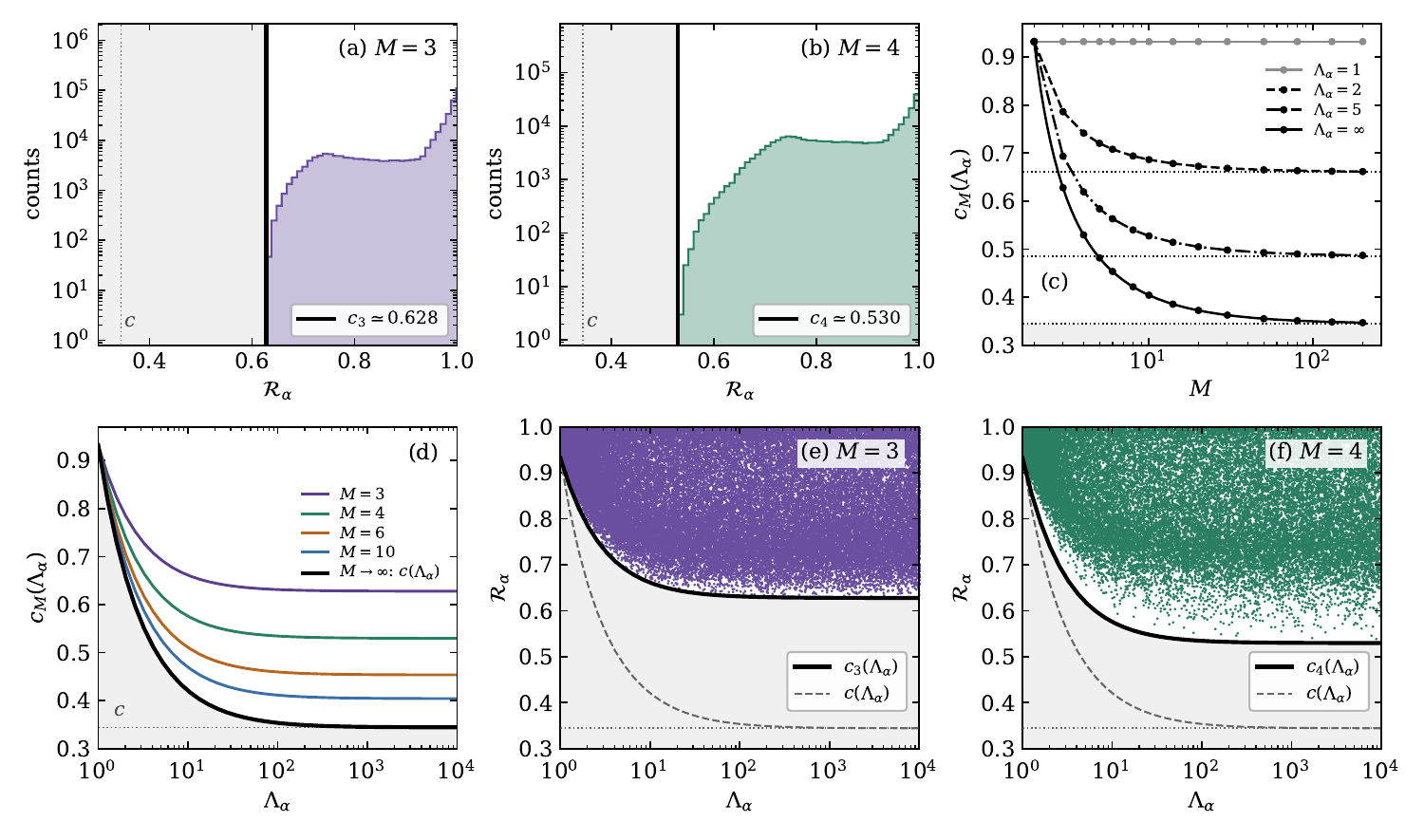}
	\caption{Heat-current TUR without TRS. (a),(b)~Histograms of the TUR ratio $\mathcal R_\alpha\equiv S_{Q_\alpha}\sigma/(2Q_\alpha^2)$ of every terminal with $Q_\alpha>0$ in $2\times10^6$ randomly sampled conductors with $M=3$ and $M=4$ terminals; solid: $c_M\equiv c_M(\infty)$, dotted: $c$. (c)~$c_M(\Lambda_\alpha)$ versus $M$ for $\Lambda_\alpha=1$ ($c_\star$), $2$, $5$, and $\infty$ ($c_M$); dotted: the corresponding $c(\Lambda_\alpha)=c_\infty(\Lambda_\alpha)$. (d) $c_M(\Lambda_\alpha)$ from Eq.~\eqref{eq:cM_definition}, as a function of the asymmetry factor $\Lambda_\alpha$ for fixed $M$. (e),(f)~The samples of (a),(b) versus their asymmetry factor; solid: $c_M(\Lambda_\alpha)$; dashed: $c(\Lambda_\alpha)$. The conductor reflects all electrons except in up to three energy intervals (boxcars) centered around $E_i$ with widths $W_i$, inside each of which the scattering matrix is a constant matrix $\boldsymbol{s}^{(i)}$ {of size $M\times M$} (Appendix~\ref{app:sampling}), so that $\Tab_{\alpha\beta}(E)=|s^{(i)}_{\alpha\beta}|^2$ for $E$ in boxcar $i$ and zero otherwise. Each point is obtained by randomly sampling reservoir temperatures, chemical potentials, $E_i$, $W_i$, and $\boldsymbol{s}^{(i)}$. One reservoir is at the lowest temperature $T_C$, the others at $T_\alpha\in(1,4)\,T_C$, and we use $\mu_\alpha,E_i\in(-2,2)\,k_{\rm B}T_C$ and $W_i\in(10^{-9},10)\,k_{\rm B}T_C$. No working mode is assigned. Shaded areas are inaccessible.}
	\label{fig:broken_trs}
\end{figure*}

The function {$c(\Lambda_\alpha)$} interpolates between the two limits of directional asymmetry, see the black curve in Fig.~\ref{fig:broken_trs}(d). For $\Lambda_\alpha=1$, $c(1)=c_\star$ and Eq.~\eqref{eq:final_QTUR_broken} reduces to the TRS result \eqref{eq:final_QTUR_multi}. For $\Lambda_\alpha\to\infty$ only the electrons entering $\alpha$ contribute, and $c(\infty)\equiv c\simeq0.344$ is a universal constant that requires no control of the asymmetry and holds even in fully chiral conductors. In between, {$c(\Lambda_\alpha)$} decreases monotonically from $c_\star$ to $c$. As in the TRS case, the infimum in Eq.~\eqref{eq:C_Lambda} is approached at $f_\alpha\to1/2$.
We emphasize that the construction leading to Eq.~\eqref{eq:final_QTUR_broken} unifies the approaches of Refs.~\cite{brandner2025thermodynamic} and~\cite{Palmqvist2025Jul} to address the breaking of time-reversal symmetry. In the latter case, a global asymmetry coefficient $\Lambda=\sup_{\alpha,\beta,E}\Tab_{\alpha\beta}/\Tab_{\beta\alpha}$ is introduced, which is however not well suited for fully chiral conductors. In the former case, a universal number like $c(\infty)$ is introduced, which gives a tight bound for chiral conductors, but is not well suited for a weak TRS breaking.

It is possible to further refine the construction leading to Eq.~\eqref{eq:final_QTUR_broken} by keeping track of the number of terminals $M$ in the conductor. This results in the improved inequality
\begin{equation}
    \mathcal R_\alpha=\frac{S_{Q_\alpha}\sigma}{2Q_\alpha^2}\ge c_M(\Lambda_\alpha),\qquad Q_\alpha>0,
\label{eq:QTUR_M_broken}
\end{equation}
where $c_M(\Lambda_\alpha)\ge c(\Lambda_\alpha)$ is non-increasing in $M$ and $\lim_{M\to\infty}c_M(\Lambda_\alpha)=c(\Lambda_\alpha)$. The refinement follows from current conservation: at each energy the transmissions $\mathcal{T}_{\beta\gamma}$ (with $\beta\neq\gamma$) form a circulation among the $M$ reservoirs (thought as nodes of a network), so that every edge along which $\alpha$ receives electrons from $\beta$ lies on closed cycles containing a return route from $\alpha$ back to $\beta$ that may involve edges not directly connected to $\alpha$. Each segment $i\to j$ of these routes carries an entropic cost $D(f_i,f_j)$, for some $i,j$ in a sequence connecting $\alpha$ to $\beta$. Such cost, neglected in Eq.~\eqref{eq:sigma_subset}, is bounded from below by a function of $f_\alpha$ and $f_\beta$ alone, which decreases as $M$ grows because a larger number of intermediate steps allows to reduce the cost of the return route. The proof is given in Appendix~\ref{app:cM}.

Figure~\ref{fig:broken_trs} shows that the TUR ratios of randomly sampled conductors with $M=3$ and $M=4$ terminals respect $c_M(\Lambda_\alpha)$ for every terminal with $Q_\alpha>0$, regardless of the working mode, and reach values close to it [panels (a),(b),(e),(f)]. Panels (c),(d) show how $c_M(\Lambda_\alpha)$ evolves for fixed $\Lambda_\alpha$ as $M$ varies and for fixed $M$ as $\Lambda_\alpha$ varies.  Without any control of the asymmetry, $c_M\equiv c_M(\infty)$ decreases from $c_3\simeq0.628$ and $c_4\simeq0.530$ towards $c\simeq 0.344$ as $M$ grows.
The heat-current TUR thus remains finite when TRS is broken, for example by a magnetic field or in chiral edge-channel transport, in analogy with charge-current bounds without TRS~\cite{brandner2025thermodynamic}.

\subsection{Heat-absorbing terminal of two-terminal machines}
\label{sec:absorbing}

Equation~\eqref{eq:final_QTUR_multi} constrains the reservoir that emits heat. In a two-terminal machine performing a useful task, the other reservoir absorbs heat: the hot one in a refrigerator ($Q_H<0$) and the cold one in a heat engine ($Q_C<0$). For single-energy transport both terminals obey Eq.~\eqref{eq:heat_TUR_single}, as discussed in Sec.~\ref{sec:single_energy_framework}. However, a generic transmission may also sample the dissipator sector, where Eq.~\eqref{eq:cstar_diss} shows that the TUR ratio can be arbitrarily small. Whether a TUR survives for the absorbed heat therefore depends on how much dissipation the working mode tolerates. Without loss of generality we take $\mu_C>\mu_H$. Along the energy axis, the dissipator sector is then $\mu_H<E<\mu_C$, the refrigerator sector $\mu_C<E<\bar E$, and the heat-engine sector $E>\bar E$, where $\bar E=(\mu_CT_H-\mu_HT_C)/(T_H-T_C)$ is the energy at which $f_H=f_C$ (Appendix~\ref{app:single_energy}).

\begin{figure}[t]
	\centering
	\includegraphics[width=\linewidth]{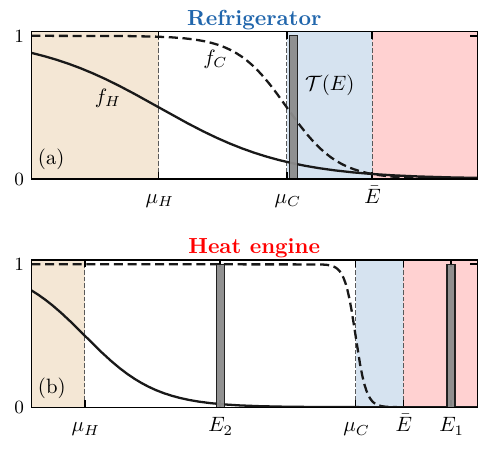}
	\caption{(a)~Refrigerator that saturates Eq.~\eqref{eq:fridge_QH}: unit transmission just above $\mu_C$. (b)~Heat engine of Eq.~\eqref{eq:engine_device}: unit transmission between at $E_2=(\mu_H+\mu_C)/2$ in the dissipator sector, and at $E_1=2\bar E-\mu_C$ in the heat-engine sector. Its TUR ratio for $Q_C$ vanishes as $z\to\infty$ with $T_C/T_H\to0$.  The background colors mark the accelerator (orange), dissipator (white), refrigerator (blue), and heat-engine (red) sectors.}
	\label{fig:devices}
\end{figure}

In a refrigerator, the heat absorbed by the hot reservoir obeys the same TUR as the heat emitted by the cold one,
\begin{equation}
\mathcal R_H \ge\ c_\star,
\label{eq:fridge_QH}
\end{equation}
 so both heat currents of a refrigerator satisfy Eq.~\eqref{eq:final_QTUR_multi}. The proof is given in Appendix~\ref{app:absorbing}. It rests on the cooling condition $Q_C>0$: the heat that the electrons transmitted in the dissipator sector deposit into the cold reservoir must be more than compensated by the heat extracted in the refrigerator sector. The transmission in the dissipator sector, together with the part of the refrigerator-sector transmission that compensates it, provides no net cooling, and for this part the TUR reduces to a bound on the noise alone. The remaining transmission lies in the refrigerator sector, where the single-energy bound \eqref{eq:heat_TUR_single} holds. The bound is tight and it is approached by an energy filter just above $\mu_C$, with $\mu_C-\mu_H=2z_\star T_H$, as sketched in  Fig.~\ref{fig:devices}(a).

In a heat engine, by contrast, the heat absorbed by the cold reservoir is not constrained by any TUR inequality. Indeed, an explicit transmission function, corresponding to the situation illustrated in Fig.~\ref{fig:devices}(b), shows it. We take $\mu_C-\mu_H=2zT_H$ with $z>0$ and two energy filters as in Sec.~\ref{sec:single_energy_framework}, of widths $w_1$ and $w_2$, one in the heat-engine sector, at $E_1=\mu_C+2(\bar E-\mu_C)=\mu_C+4zT_HT_C/(T_H-T_C)$, chosen such that $x(E_1)=z$, and one in the dissipator sector, at $E_2=(\mu_H+\mu_C)/2$. The widths are chosen such that the charge current $I$ from the hot to the cold reservoir vanishes, $I\to0^+$,
\begin{equation}
w_1\,[f_H(E_1)-f_C(E_1)]=w_2\,[f_C(E_2)-f_H(E_2)].
\label{eq:engine_widths}
\end{equation}
The power is $P=(\mu_C-\mu_H)I\to0^+$ so the device is a heat engine at the edge of its working mode for any $z$ and any $T_C<T_H$. Adding the contributions \eqref{eq:single_energy_transport} of the two filters, which by Eq.~\eqref{eq:engine_widths} enter with the same prefactor, and using Eq.~\eqref{eq:entropy_definition} with $Q_H\to-Q_C$, which holds for $P=Q_H+Q_C\to0^+$, we find
\begin{equation}
\mathcal R_C=\frac{T_H-T_C}{2T_H}\,\frac{a_C^2(E_1)\,y_1+a_C^2(E_2)\,y_2}{a_C(E_1)+|a_C(E_2)|},
\label{eq:engine_device}
\end{equation}
where $y_i=y(x(E_i),u(E_i))$, with the function $y$ defined in Eq.~\eqref{eq:y_fermion}.

With these energies, $a_C(E_1)=4zT_H/(T_H-T_C)$ and $a_C(E_2)=-zT_H/T_C$. Since $x(E_1)=z$, Eq.~\eqref{eq:bound_EF} gives $y_1\le\coth z$. Moreover, $a_H(E_2)=z$ and $|a_C(E_2)|=zT_H/T_C\ge z$. Writing the Fermi functions as $f_\alpha=[1-\tanh(a_\alpha/2)]/2$, the function $y_2=y(x(E_2),u(E_2))$ is
\begin{equation}
y_2=\frac{\cosh^{-2}\frac{z}{2}+\cosh^{-2}\frac{|a_C(E_2)|}{2}}{2\tanh\frac{z}{2}+2\tanh\frac{|a_C(E_2)|}{2}}\ \le\ \frac{1}{\sinh z}.
\end{equation}
The bound is the value of $y_2$ for $|a_C(E_2)|=z$, and a larger $|a_C(E_2)|$ lowers the numerator and raises the denominator. Dropping $a_C(E_1)$ from the denominator of Eq.~\eqref{eq:engine_device} then gives
\begin{equation}
\mathcal R_C\le\frac{8T_C}{T_H-T_C}\,z\coth z+\frac{T_H-T_C}{2T_C}\frac{z}{\sinh z}.
\end{equation}
 The right-hand side has the form $Ar+B/r$ with $r=T_C/(T_H-T_C)$, so its minimum over the temperatures at fixed $z$, attained at $r=\sqrt{B/A}=1/(4\sqrt{\cosh z})$, is $2\sqrt{AB}=4z\sqrt{\cosh z}/\sinh z$. Therefore
\begin{equation}
\inf_{P>0}\
\mathcal R_C\le\ \inf_{z>0}\left[\frac{4z\sqrt{\cosh z}}{\sinh z}\right]=0,
\label{eq:engine_inf}
\end{equation}
where the first infimum runs over all heat engines and the second is approached as $z\to\infty$, for which the optimal $T_C/T_H$ vanishes. 

The two working modes differ in the constraint they impose. The condition $P>0$ only counts particles: it admits one electron transmitted in the dissipator sector per electron transmitted in the heat-engine sector, whatever heat it deposits. The cooling condition $Q_C>0$ of a refrigerator is instead a heat balance, which makes such electrons too costly. A slightly wider filter at $E_2$ turns the device of Fig.~\ref{fig:devices}(b) into an accelerator ($P<0$, $Q_H>0$) with the same limiting ratio, so the cold terminal of an accelerator obeys no universal bound either.

\begin{table}[t]
\centering
\small
\renewcommand{\arraystretch}{1.25}\setlength{\tabcolsep}{4pt}
\begin{tabular}{lllc}
\hline\hline
Setting & Current & $\mathcal{R}_\alpha\ge \Xi$\rule[-2.4ex]{0pt}{6ex} & Eq.\\
\hline
\multicolumn{4}{l}{\emph{Any $M$}}\\
With TRS & $Q_\alpha>0$ & $\Xi=c_\star$ & \eqref{eq:final_QTUR_multi}\\
Broken TRS & $Q_\alpha>0$ & $\Xi=c$ & \eqref{eq:final_QTUR_broken}\\
\hline
\multicolumn{4}{l}{\emph{Two terminals}}\\
Refrigerator & $Q_C>0$ & $\Xi=c_\star$ & \\
 & $Q_H<0$ & $\Xi=c_\star$ & \eqref{eq:fridge_QH}\\
Heat engine & $Q_H>0$ & $\Xi=c_\star$ & \\
 & $Q_C<0$ & none & \eqref{eq:engine_inf}\\
Accelerator & $Q_H>0$ & $\Xi=c_\star$ &\\
 & $Q_C<0$ & none & \eqref{eq:engine_inf}\\
Dissipator & $Q_H,Q_C<0$ & none & \eqref{eq:cstar_diss}\\
\hline\hline
\end{tabular}
\caption{Universal lower bounds $\Xi$ on the heat-current TUR ratio $\mathcal R_\alpha\equiv S_{Q_\alpha}\sigma/(2Q_\alpha^2)$, valid for any temperatures, transmissions, and number of channels, with $c_\star\simeq0.932$ and $c\simeq0.344$. ``None'' means that explicit examples making the TUR ratio arbitrarily small can be found. By ``universal'' we mean that the bounds do not depend on the details of the conductors, such as the directional asymmetry of transmissions or the number of terminals. Such details are incorporated in Eq.~\eqref{eq:QTUR_M_broken}.}
\label{tab:summary}
\end{table}

\section{Summary and conclusions}
\label{sec:conclusion}

We have derived thermodynamic uncertainty relations for the heat currents of coherent multiterminal fermionic conductors that involve only the heat current, its noise, and the total entropy-production rate. Under TRS, every heat-emitting reservoir obeys $S_{Q_\alpha}\sigma/(2Q_\alpha^2)\ge c_\star$ with the universal prefactor $c_\star\simeq0.932$, for any number of terminals and channels and any energy dependence of the transmissions. The bound is tight, being approached by a narrow energy filter, and the same constant bounds the charge-current TUR ratio of a coherent heat engine~\cite{Sobrino2026July}. In both cases the classical TUR can be violated by less than $7\%$.

When TRS is broken, a bound of the same form still holds, with a smaller prefactor. This prefactor depends on the conductor only through the asymmetry factor $\Lambda_\alpha$, and decreases from $c_\star$ for reciprocal transmissions to $c\simeq0.344$ when the transmissions are strictly one-directional, as in edge-channel transport. Since $c$ holds for any asymmetry, emitted heat currents obey a universal TUR even in fully chiral conductors, with violations of the classical TUR below $66\%$. For a fixed number $M$ of terminals we also find a tighter bound, with prefactor $c_M(\Lambda_\alpha)$, and a numerical exploration over randomly sampled conductors and reservoir parameters indicates that it can be saturated. For arbitrary asymmetry, $c_3\simeq0.628$ and $c_4\simeq0.530$.

For the heat absorbed by a reservoir of a two-terminal machine, the existence of a bound depends on the working mode. Both heat currents of a refrigerator obey the bound with $c_\star$. In a heat engine, only the heat extracted from the hot reservoir is constrained. The difference comes from the conditions that define the two modes. Cooling is a condition on the heat exchanged with the cold reservoir, whereas positive power is a condition on the number of transmitted electrons only.

\section*{Acknowledgements}
We are grateful to Rosario Fazio for useful discussions.
A large language model (Claude Opus 5.5 by Anthropic) was used in producing this work, with the following scope: assistance in deriving bounds without time-reversal symmetry (Sec.~\ref{sec:heat_multi_broken} and especially Appendix \ref{app:cM}) and the results for the heat-absorbing terminal (Sec.~\ref{sec:absorbing} and Appendix~\ref{app:absorbing}); writing code for the numerical sampling and for the figures; and improving clarity of the text. All results, derivations, and text were verified by the authors, who take full responsibility for the content of the paper.

We acknowledge support from the European Union's Horizon Europe programme. Funding was provided by Marie Sk\l{}odowska-Curie Grant Agreements No.~101148213, EATTS (N.S.), and No.~101205255, FLUTE (M.A.).

\appendix

\section{Single-energy working-mode analysis}
\label{app:single_energy}

In this Appendix we analyze the working-mode structure of the single-energy (perfect energy filter) problem introduced in Sec.~\ref{sec:single_energy_framework}, Eqs.~\eqref{eq:single_energy_transport}-\eqref{eq:y_fermion}, for a two-terminal configuration.

We use the notation $\alpha\in\{H,C\}$ with $T_H>T_C$, a single transmission $\Tab(E)\equiv\Tab_{HC}(E)$, and write $I\equiv I_H=-I_C$  for the charge current, given by Eq.~\eqref{eq:currents_kernel_form} with $E-\mu_\alpha$ replaced by the electron charge $e$. The output power is $P=Q_H+Q_C=\delta\mu\, I/e$, with $\delta\mu=\mu_C-\mu_H$. The signs of $(Q_H,Q_C,P)$ define the working mode of a two-terminal machine: heat engine ($Q_H>0$, $Q_C<0$, $P>0$), refrigerator/heat pump ($Q_H<0$, $Q_C>0$, $P<0$), accelerator ($Q_H>0$, $Q_C<0$, $P<0$), and dissipator ($Q_H<0$, $Q_C<0$, $P<0$). The first two perform a useful task and we refer to them as \emph{useful working modes}. The heat currents and the power in the four modes are illustrated in Fig.~\ref{fig:modes}(a).

The signs of $Q_H$, $Q_C$, and $P$ at a single energy are determined by the position of the point $(x(E_0),u(E_0))$. Using $P=(T_H-T_C)u^*I/e$ with
\begin{subequations}
\begin{align}
	u^*&\equiv u(E)-\tau x(E)=\frac{\mu_C-\mu_H}{T_H-T_C},\\
	\tau&=\frac{T_H+T_C}{T_H-T_C}\ >1,
\end{align}
\end{subequations}
which is \emph{independent of energy}, and recalling that $I$ and $x(E_0)$ share the same sign, one finds
\begin{equation}
	P>0
	\iff
	\begin{cases}
		u(E_0)>\tau x(E_0) & (I>0),\\[2pt]
		u(E_0)<\tau x(E_0) & (I<0),
	\end{cases}
\end{equation}
which automatically implies $Q_H>0$ and $Q_C<0$, i.e.\ heat-engine operation. Since $\tau>1$, the heat-engine region is a subregion of the sector $|u(E_0)|>|x(E_0)|$, and the regions $x<u<\tau x$ (for $I>0$) or $\tau x<u<x$ (for $I<0$) correspond to the accelerator ($Q_H>0$, $Q_C<0$, $P<0$). Similarly, refrigerator operation is characterized by
\begin{equation}
	Q_C>0\iff
	\begin{cases}
		u(E_0)<-x(E_0) & (I>0),\\[2pt]
		u(E_0)>-x(E_0) & (I<0),
	\end{cases}
\end{equation}
which implies $Q_H<0$ and $P<0$. Finally, the sector $|u(E_0)|<|x(E_0)|$, has $Q_H$, $Q_C$, and $P$ all negative: the dissipator. In summary, useful working modes and the accelerator lie in $|u(E_0)|\ge|x(E_0)|$, while the dissipator fills its complement. For $\mu_C>\mu_H$, the sectors are ordered along the energy axis as accelerator ($E<\mu_H$), dissipator  ($\mu_H<E<\mu_C$), refrigerator ($\mu_C<E<\bar E$),  and heat engine ($E>\bar E$), where $\bar E=(\mu_CT_H-\mu_HT_C)/(T_H-T_C)$ is the energy at which $f_H=f_C$, see Fig.~\ref{fig:modes}(b).

The inequalities~\eqref{eq:bound_EF} and~\eqref{eq:bound_EF_dissipator} follow from the sector analysis above together with the monotonicity \eqref{eq:y_monotonic}. Across the useful/accelerator region $|u|\ge|x|$, the kernel ratio ranges from $y_{\rm EF}^{\min}(|x|)$ at the boundary to $\coth|x|$ deep inside a sector. In the dissipator sector $|u|<|x|$, it instead lies between the value $1/\sinh|x|$ and $y_{\rm EF}^{\min}(|x|)$.

\section{Scattering matrices of the sampled conductors}
\label{app:sampling}
In this Appendix we describe the scattering matrices of the conductors sampled in Fig.~\ref{fig:broken_trs}. These conductors have one channel per lead and transmit only inside up to three energy intervals (boxcars) of positions $E_i$ and finite widths $W_i$: outside these intervals every electron is reflected back into its lead, and inside a boxcar the $M\times M$ scattering matrix $\boldsymbol{s}$ is independent of energy, with $s_{\alpha\beta}$ the amplitude to be scattered from lead $\beta$ into lead $\alpha$ and $\Tab_{\alpha\beta}=|s_{\alpha\beta}|^2$. Each boxcar has its own $\boldsymbol{s}$, given by the product of two elementary operations,
\begin{equation}
	\boldsymbol{s}=\boldsymbol{BP}.
\end{equation}
It is fixed by three random parameters, drawn independently for every boxcar: a permutation $\pi$ of the $M$ contacts, uniform over the $M!$ permutations; a pair of contacts $i\neq j$, uniform over the $M(M-1)/2$ pairs; and a transmission $t$, log-uniform in $(10^{-4},1)$. Nothing else in $\boldsymbol{s}$ is random.

The first factor, $\boldsymbol{P}$, is the permutation matrix of $\pi$: an electron entering from contact $\mu$ leaves through contact $\pi(\mu)$, so that $P_{\pi(\mu)\mu}=1$ and all other elements vanish. Contacts with $\pi(\mu)=\mu$ reflect perfectly. A cyclic permutation describes chiral transport, as along an edge channel that passes the contacts in sequence: electrons are transmitted from each contact to the next but never back.

The second factor, $\boldsymbol{B}$, is a beam splitter of transmission $t$ acting on the contacts $i$ and $j$,
\begin{equation}
	B_{ii}=B_{jj}=\sqrt{1-t},\qquad B_{ij}=-B_{ji}=\sqrt{t},
\end{equation}
with $B_{\gamma\gamma}=1$ for the other contacts and all other elements zero. It sends to $j$ a fraction $t$ of the electrons that $\boldsymbol{P}$ would send to $i$, and vice versa. Both $\boldsymbol{P}$ and $\boldsymbol{B}$ are unitary, so $\boldsymbol{s}$ is unitary and the sum rules \eqref{eq:sumrules} hold. Since $\boldsymbol{s}$ is in general not symmetric, TRS is broken.

\section{Proof of Eq.~\eqref{eq:QTUR_M_broken}}
\label{app:cM}

The bound~\eqref{eq:final_QTUR_broken} rests on Eq.~\eqref{eq:sigma_subset}, which retains only the terms of the entropy production~\eqref{eq:sigma_D_identity} that involve the selected terminal $\alpha$. Here we show that current conservation allows one to recover part of the discarded terms, in a form that depends only on $f_\alpha$, $f_\beta$, and the number of terminals $M$, thus improving the bound. Unless stated otherwise, all relations hold at a fixed energy, which we leave implicit.

Thanks to current conservation, $\sum_{\beta\gamma}\Tab_{\beta\gamma}(\varphi_\gamma-\varphi_\beta)=0$ for any vector $\varphi=(\varphi_1,\dots,\varphi_M)$ with a number of components equal to the number of reservoirs. Therefore, the entropy production can be rewritten as
\begin{equation}
    \sigma=\int\frac{\dd E}{h}\sum_{\beta\gamma}\Tab_{\beta\gamma}[D(f_\beta,f_\gamma)+(\varphi_\gamma-\varphi_\beta)]\,.
\label{eq:sigma_shifted}
\end{equation}
Now, if
\begin{equation}
	\varphi_\beta-\varphi_\gamma\le D(f_\beta,f_\gamma)\qquad\text{for all }\beta,\gamma,
	\label{eq:phi_condition}
\end{equation}
every term in the sum is non-negative, and we can discard terms as done in the main text. Using $\Tab_{\beta\alpha}\ge\Tab_{\alpha\beta}/\Lambda_\alpha$, this leads to
\begin{equation}
	\begin{split}
	\sigma\ge\sum_{\beta\neq\alpha}\int_{\mathcal P_{\alpha\beta}}\frac{\dd E}{h}\Tab_{\alpha\beta}\Big[&D(f_\alpha,f_\beta)+\frac{D(f_\beta,f_\alpha)}{\Lambda_\alpha}\\
	&+\Big(1-\frac{1}{\Lambda_\alpha}\Big)(\varphi_\beta-\varphi_\alpha)\Big],
	\end{split}
	\label{eq:sigma_Lambda_M}
\end{equation}
where we also restricted the integration domain to the sets $\mathcal{P}_{\alpha\beta}$. When all components of $\varphi$ are equal, this is exactly Eq.~\eqref{eq:sigma_subset}. A suitable choice of $\varphi$, subject to the requirement~\eqref{eq:phi_condition}, allows us to improve the bound. In particular, the larger $\varphi_\beta-\varphi_\alpha$ in Eq.~\eqref{eq:sigma_Lambda_M}, the better the improvement, so the task is to choose quantities satisfying Eq.~\eqref{eq:phi_condition} with $\varphi_\beta-\varphi_\alpha$ as large as possible for every $\beta$. We now show that such terms are related to the entropic cost associated with transmission between pairs of reservoirs different from the selected terminal $\alpha$.

In order to do this, we notice that current conservation implies
\begin{equation}
	\sum_{\gamma\neq\beta}\Tab_{\beta\gamma}=\sum_{\gamma\neq\beta}\Tab_{\gamma\beta}\qquad\forall\beta.
	\label{eq:circulation}
\end{equation}
Mathematically, this means that the transmissions $\Tab_{\beta\gamma}$ (with $\beta\neq\gamma$) form a circulation on a directed graph whose nodes are the reservoirs $\beta,\gamma=1,\dots M$. In such a network, the edge $\overrightarrow{\gamma\beta}$ going from $\gamma$ to $\beta$ carries a weight given by the transmission $\Tab_{\beta\gamma}$. In the same context, Eq.~\eqref{eq:sigma_D_identity} assigns to the edge $\overrightarrow{\gamma\beta}$ the non-negative cost $D(f_\beta,f_\gamma)$, and $\sigma$ is the energy integral of the sum over all edges of weight times cost. Similarly, Eq.~\eqref{eq:sigma_shifted} assigns to $\overrightarrow{\gamma\beta}$ the modified cost $D(f_\beta,f_\gamma)+(\varphi_\gamma-\varphi_\beta)$.

Now, any circulation can be decomposed as a sum of (closed) cycles $C_k$~\cite{Ahuja1993}
\begin{equation}
    \Tab_{\beta\gamma}=\sum_{k}^{}\omega_k\chi_{\beta\gamma}^{(C_k)},
\label{eq:circulation_decomposition}
\end{equation}
where $\omega_k>0$, $\chi_{\beta\gamma}^{(C_k)}=1$ if the edge $\overrightarrow{\gamma\beta}$ belongs to the cycle $C_k$ and zero otherwise. The decomposition is not unique, but it shows that every edge $\overrightarrow{\gamma\beta}$ lies on a cycle that therefore contains a route from $\beta$ back to $\gamma$. Such routes involve a cost, as is clear by rewriting the entropy production as [by using \eqref{eq:circulation_decomposition}]
\begin{equation}
    \sigma=\int\frac{\dd E}{h}\sum_k \omega_k\sum_{\overrightarrow{\gamma\beta}\in C_k}D(f_\beta,f_\gamma).
\end{equation}
Equation~\eqref{eq:sigma_subset} only contains the costs $D(f_\alpha,f_\beta)$ and $D(f_\beta,f_\alpha)$ associated to ``direct'' links from $\beta$  to $\alpha$ or from $\alpha$ to $\beta$, without involving other reservoirs. Thanks to a suitable choice of $\varphi$ it is possible to recover some of the neglected costs.

For an arbitrary route $\nu=(\nu_0,\nu_1,\dots,\nu_n)$ of reservoirs we define the cost
\begin{equation}
	K[\nu]=\sum_{k=1}^{n}D(f_{\nu_k},f_{\nu_{k-1}}).
\end{equation} To improve the bound we want $\varphi_\beta-\varphi_\alpha$ as large as possible.
The inequality~\eqref{eq:phi_condition}, however, imposes a constraint on its magnitude: writing it for each step of a route from $\alpha=\nu_0$ to $\xi=\nu_n$ and summing, we get $\varphi_\xi-\varphi_\alpha\le K[\nu]$. Since this must hold for every possible route from $\alpha$ to $\xi$, we have
\begin{equation}
	\varphi_\xi-\varphi_\alpha\le d_{\xi,\alpha}\equiv\min_{\nu:\,\alpha\to\xi}K[\nu],
	\label{eq:shortest_path}
\end{equation}
where the minimization runs over all possible routes from $\alpha$ to $\xi$ and $d_{\xi,\alpha}$ is thus the cost of the cheapest among such routes. Choosing $\varphi_\xi=d_{\xi,\alpha}$, we have $\varphi_\alpha=0$ (obtained with the empty sequence). Moreover, Eq.~\eqref{eq:phi_condition} is satisfied: a cheapest route to $\gamma$ followed by the edge $\overrightarrow{\gamma\beta}$ is a route to $\beta$, so that $\varphi_\beta=d_{\beta,\alpha}\le d_{\gamma,\alpha}+D(f_\beta,f_\gamma)=\varphi_\gamma+D(f_\beta,f_\gamma)$.

With this choice, the modified cost of the edge $\overrightarrow{\beta\alpha}$, according to Eq.~\eqref{eq:sigma_shifted}, is $D(f_\alpha,f_\beta)+d_{\beta,\alpha}$, i.e., the original cost of this edge according to Eq.~\eqref{eq:sigma_D_identity}, plus that of the cheapest route from $\alpha$ back to $\beta$, whereas every edge along a cheapest route from $\alpha$ has vanishing modified cost. Since any cycle through the edge $\overrightarrow{\beta\alpha}$ consists of this edge and a route from $\alpha$ to $\beta$, its cost is at least $D(f_\alpha,f_\beta)+d_{\beta,\alpha}$. The reweighting thus transfers to the edge entering $\alpha$ the minimal cost of closing any cycle through it, which is the part of $\sigma$ that Eq.~\eqref{eq:sigma_subset} loses. 

The final step is to bound $d_{\beta,\alpha}$ from below in terms of $f_\alpha$, $f_\beta$, and $M$. This is done by a minimization over the occupations of the intermediate reservoirs in the cheapest route from $\alpha$ to $\beta$, namely,
$d_{\beta,\alpha}\ge R_M(f_\alpha,f_\beta)$, with
\begin{equation}
	R_M(f_\alpha,f_\beta)\equiv\inf_{f_{\nu_1},\dots,f_{\nu_{M-2}}\in(0,1)}\ \sum_{k=1}^{M-1}D(f_{\nu_k},f_{\nu_{k-1}}),
	\label{eq:RM_definition}
\end{equation}
where $f_0=f_\alpha$ and $f_{M-1}=f_\beta$. The sum contains at most $M-1$ terms because cheapest routes never visit the same reservoir twice. Routes with fewer than $M-1$ steps are included by setting $f_{\nu_k}=f_{\nu_{k-1}}$ for some $k$ at no additional cost, since $D(\bullet,\bullet)=0$. Inserting $\varphi_\beta=d_{\beta,\alpha}\ge R_M(f_\alpha,f_\beta)$ into Eq.~\eqref{eq:sigma_Lambda_M},
\begin{equation}
	\begin{split}
	\sigma\ge\sum_{\beta\neq\alpha}\int_{\mathcal P_{\alpha\beta}}\frac{\dd E}{h}\Tab_{\alpha\beta}\Big[&D(f_\alpha,f_\beta)+\frac{D(f_\beta,f_\alpha)}{\Lambda_\alpha}\\
	&+\Big(1-\frac{1}{\Lambda_\alpha}\Big)R_M(f_\alpha,f_\beta)\Big].
	\end{split}
	\label{eq:sigma_RM}
\end{equation}
This inequality is the improved version of Eq.~\eqref{eq:sigma_Lambda}, and involves only the occupations of $\alpha$ and $\beta$.
The function $R_M(p,q)$ is the smallest entropy cost of changing the occupation from $p$ to $q$ in at most $M-1$ steps. The cost of changing $p$ by a small amount $\delta$ is $D(p+\delta,p)\simeq\delta^2/[2p(1-p)]$ and scales quadratically, so that splitting a change into more steps reduces its cost. This is analogous to the process of changing the temperature of a body from $T_1$ to $T_2$ by letting it equilibrate with a bath: if the change happens through consecutive equilibrations with a large number of intermediate baths, the produced entropy decreases.

The remaining steps are those that led to Eq.~\eqref{eq:final_QTUR_broken}. The Cauchy-Schwarz bound $Q_\alpha^2\le S_{Q_\alpha}\mathcal L_\alpha$ of Eq.~\eqref{eq:CS_KL_broken} does not involve the entropy production and is unchanged. Since $D(1-f_\alpha,1-f_\beta)=D(f_\alpha,f_\beta)$, replacing every $f_{\nu_k}$ in Eq.~\eqref{eq:RM_definition} by $1-f_{\nu_k}$ shows that $R_M(1-f_\alpha,1-f_\beta)=R_M(f_\alpha,f_\beta)$, so the particle-hole transformation again reduces the sets $\mathcal P_{\alpha\beta}$ to the domain $0<f_\beta<f_\alpha<1/2$. The largest number $c_M(\Lambda_\alpha)$ such that
\begin{equation}
	\begin{split}
	&\frac{(f_\alpha-f_\beta)^2}{f_\alpha(1-f_\alpha)+f_\beta(1-f_\beta)}\ \le\ \frac{1}{2c_M(\Lambda_\alpha)}\\
	&\times\Big[D(f_\alpha,f_\beta)+\frac{D(f_\beta,f_\alpha)}{\Lambda_\alpha}+\Big(1-\frac{1}{\Lambda_\alpha}\Big)R_M(f_\alpha,f_\beta)\Big]
	\end{split}
	\label{eq:cM_pointwise}
\end{equation}
throughout this domain is
\begin{equation}
	\begin{split}
	&c_M(\Lambda_\alpha)=\inf_{0<f_\beta<f_\alpha<1/2}\ \frac{f_\alpha(1-f_\alpha)+f_\beta(1-f_\beta)}{2(f_\alpha-f_\beta)^2}\\
	&\times\Big[D(f_\alpha,f_\beta)+\frac{D(f_\beta,f_\alpha)}{\Lambda_\alpha}+\Big(1-\frac{1}{\Lambda_\alpha}\Big)R_M(f_\alpha,f_\beta)\Big].
	\end{split}
	\label{eq:cM_definition}
\end{equation}
Multiplying Eq.~\eqref{eq:cM_pointwise} by $\Tab_{\alpha\beta}$, integrating over $\mathcal P_{\alpha\beta}$, and summing over $\beta\neq\alpha$ gives, by Eq.~\eqref{eq:sigma_RM}, $\mathcal L_\alpha\le\sigma/[2c_M(\Lambda_\alpha)]$. Inserting this into Eq.~\eqref{eq:CS_KL_broken},
\begin{equation}
	\frac{S_{Q_\alpha}\sigma}{2Q_\alpha^2}\ \ge\ c_M(\Lambda_\alpha),
	\qquad Q_\alpha>0,
\end{equation}
for any $M$-terminal conductor with asymmetry factor $\Lambda_\alpha$, any number of channels, and any energy dependence of the scattering matrix.

Finally, we prove that $\lim_{M\to\infty} c_M(\Lambda_\alpha)=c(\Lambda_\alpha)$. This is done in two steps. Denote by $F_M(f_\alpha,f_\beta)$ and $F(f_\alpha,f_\beta)$ the functions minimized in Eqs.~\eqref{eq:cM_definition} and~\eqref{eq:C_Lambda}. First, since $R_M\ge 0$ and $\Lambda_\alpha\ge 1$, $F_M\ge F$ at every occupations $(f_\alpha,f_\beta)$ and so $c_M(\Lambda_\alpha)=\inf F_M\ge\inf F = c(\Lambda_\alpha)$ for every $M$. Next, we use the bound $D(f_\nu,f_\mu)\le (f_\nu-f_\mu)^2/[f_\nu(1-f_\nu)]$ (consequence of relative entropy being bounded by the $\chi^2$-divergence). Applying it to $M-1$ steps with equally spaced intermediate occupations $f_{k}=f_\alpha-k(f_\alpha-f_\beta)/(M-1)$ between $f_\alpha$ and $f_\beta$, we get
\begin{equation}
    R_M(f_\alpha,f_\beta)\le\sum_{k=1}^{M-1}D(f_{k},f_{{k-1}})\le\frac{1}{M-1}\frac{(f_\alpha-f_\beta)^2}{f_\beta(1-f_\beta)}
\label{eq:RM-bound}
\end{equation}
where in the last step we also used that $f_{k}\in[f_\beta,f_\alpha]\subset(0,1/2)$, where $f_{k}(1-f_{k})\ge f_\beta(1-f_\beta)$. Therefore, $F_M\to F$ at every point $(f_\alpha,f_\beta)$ in the domain $0<f_\beta<f_\alpha<1/2$. For any $\epsilon>0$, choose a point $(p,q)$ such that $F(p,q)\le c(\Lambda_\alpha)+\epsilon$. Thanks to Eq.~\eqref{eq:RM-bound} we know that there is an $M_\epsilon$ such that $F_M(p,q)\le F(p,q)+\epsilon$ for all $M\ge M_\epsilon$. Then, $c_M(\Lambda_\alpha)\le F_M(p,q)\le F(p,q)+\epsilon\le c(\Lambda_\alpha)+2\epsilon$. Combining the two steps, we thus conclude $c(\Lambda_\alpha)\le c_M(\Lambda_\alpha)\le c(\Lambda_\alpha)+2\epsilon$ for $M\ge M_\epsilon$ and arbitrary $\epsilon>0$, showing the limit we wanted to prove.

\section{Heat absorbed by the hot reservoir of a refrigerator}
\label{app:absorbing}

In this Appendix we prove Eq.~\eqref{eq:fridge_QH}: the heat current $Q_H<0$ of a refrigerator, $Q_C>0$, obeys the TUR with the prefactor $c_\star$. 

For two terminals we write $\Tab\equiv\Tab_{HC}=\Tab_{CH}$, $(x,u)\equiv(x_{HC},u_{HC})$, and $\theta\equiv T_C/T_H$. The particle-hole transformation $E-\mu_\alpha\to-(E-\mu_\alpha)$ leaves heat currents, noises, and $\sigma$ unchanged, so we take $\delta\mu=\mu_C-\mu_H>0$. The arguments of the two Fermi functions are related by
\begin{equation}
a_H=\theta\,a_C+\frac{\delta\mu}{T_H}.
\label{eq:app_affinities}
\end{equation}
Two of the single-energy sectors of Fig.~\ref{fig:modes}(b) matter here: the dissipator sector, $\mu_H<E<\mu_C$, where $a_C<0<a_H$, and the refrigerator sector, $\mu_C<E<\bar E$, where $0<a_C<a_H$. In both, $f_C>f_H$ and $2|x|=a_H-a_C$.

Let $\bar{\mathcal P}\equiv\bar{\mathcal P}_{HC}$ be the complement of the set $\mathcal P_{HC}$ of Eq.~\eqref{eq:window_multi}, i.e., the energies at which the integrand of $Q_H$ in Eq.~\eqref{eq:currents_kernel_form} is not positive. For $\delta\mu>0$ it is the interval $\mu_H\le E\le\bar E$, formed by the dissipator and refrigerator sectors. In both sectors $f_C>f_H$, so the electrons flow from the cold to the hot reservoir; the sectors differ only in the sign of the heat that these electrons carry out of the cold reservoir. The particle flow is described by the particle current per unit energy
\begin{equation}
j(E)\equiv\frac{\Tab(E)\,[f_C(E)-f_H(E)]}{h}\ \ge0 .
\end{equation}
We denote by
\begin{subequations}
\label{eq:app_W_integrals}
\begin{align}
Q_{\bar{\mathcal P}}&=T_H\int_{\bar{\mathcal P}}\dd E\,a_H\,j,\\
S_{\bar{\mathcal P}}&=T_H^2\int_{\bar{\mathcal P}}\dd E\,a_H^2\,y\,j,\\
\sigma_{\bar{\mathcal P}}&=\int_{\bar{\mathcal P}}\dd E\,(a_H-a_C)\,j
\end{align}
\end{subequations}
the heat absorbed at these energies, their thermal noise [Eq.~\eqref{eq:Sth_multi} with $g_{S,\rm th}=y\,|g_I|$], and their entropy production. The energies outside $\bar{\mathcal P}$ only reduce the absorbed heat, $|Q_H|\le Q_{\bar{\mathcal P}}$. They add instead to the noise and to the entropy production, whose integrands are non-negative, so that $S_{Q_H}\ge S_{Q_H}^{\rm th}\ge S_{\bar{\mathcal P}}$ and $\sigma\ge\sigma_{\bar{\mathcal P}}$. Therefore
\begin{equation}
\frac{S_{Q_H}\sigma}{2Q_H^2}\ \ge\ \frac{S_{\bar{\mathcal P}}\,\sigma_{\bar{\mathcal P}}}{2Q_{\bar{\mathcal P}}^2}.
\label{eq:app_NXA}
\end{equation}

The cooling condition restricts $j$. An electron transmitted at an energy of $\bar{\mathcal P}$ extracts the heat $E-\mu_C=T_Ca_C$ from the cold reservoir, which is positive in the refrigerator sector and negative in the dissipator sector. The energies outside $\bar{\mathcal P}$ only heat the cold reservoir, so $Q_C\le T_C\int_{\bar{\mathcal P}}\dd E\,a_C\,j$, and $Q_C>0$ requires
\begin{equation}
\int_{\bar{\mathcal P}}\dd E\,a_C\,j\ >0 .
\label{eq:app_r_limits}
\end{equation}
This is the only property of the working mode that the proof uses.

By Eq.~\eqref{eq:app_r_limits}, the heat that the dissipator sector deposits into the cold reservoir is a fraction $\kappa<1$ of the heat that the refrigerator sector extracts from it,
\begin{equation}
\kappa\equiv\frac{\int_{\mu_H}^{\mu_C}\dd E\,|a_C|\,j}{\int_{\mu_C}^{\bar E}\dd E\,a_C\,j}\ <1 .
\end{equation}
We split the current accordingly, $j=j_A+j_B$: $j_A$ consists of the dissipator sector and of a fraction $\kappa$ of the refrigerator sector, and $j_B$ of the remaining fraction $1-\kappa$ of the refrigerator sector,
\begin{subequations}
\begin{align}
j_A&=\begin{cases}j, & E<\mu_C,\\ \kappa\,j, & E>\mu_C,\end{cases}\\
j_B&=\begin{cases}0, & E<\mu_C,\\ (1-\kappa)\,j, & E>\mu_C.\end{cases}
\end{align}
\end{subequations}
The integrals \eqref{eq:app_W_integrals} split in the same way, $Q_{\bar{\mathcal P}}=Q_A+Q_B$, $S_{\bar{\mathcal P}}=S_A+S_B$, and $\sigma_{\bar{\mathcal P}}=\sigma_A+\sigma_B$, where the subscript indicates that $j$ is replaced by $j_A$ or $j_B$. We show that each part obeys the bound.

Part $B$ contains only refrigerator energies, which lie in the sector $|u|>|x|$ and obey the single-energy TUR, Eq.~\eqref{eq:heat_TUR_single}, i.e.\ $1/y\le|x|/c_\star=(a_H-a_C)/2c_\star$. As in Sec.~\ref{sec:heat_multi_trs}, the Cauchy-Schwarz inequality then gives
\begin{equation}
Q_B^2\le T_H^2\int_{\bar{\mathcal P}}\dd E\,a_H^2\,y\,j_B\int_{\bar{\mathcal P}}\dd E\,\frac{j_B}{y}\le\frac{S_B\,\sigma_B}{2c_\star}.
\label{eq:app_B}
\end{equation}

In part $A$ there is no net cooling, $\int_{\bar{\mathcal P}}\dd E\,a_C\,j_A=0$, which follows from the definition of $\kappa$. As a result, the entropy production takes the simple form $\sigma_A=\int_{\bar{\mathcal P}}\dd E\,a_H\,j_A=Q_A/T_H$, involving only the hot reservoir. For this part the TUR reduces to a bound on the noise alone, $S_A\ge2c_\star T_HQ_A$. To prove it we use the inequality
\begin{equation}
\Delta\equiv a_H\,y- c_\star\big[2+a_C\coth(a_H/2)\big]\ge 0,
\label{eq:app_support}
\end{equation}
valid for $a_H>0$ and $a_C<a_H$, with equality at $(a_H,a_C)=(2z_\star,0)$, which we prove in Appendix~\ref{app:support_proof}. Multiplying it by $T_H^2a_Hj_A$ and integrating,
\begin{equation}
S_A\ \ge\ 2c_\star T_HQ_A+c_\star T_H^2\int_{\bar{\mathcal P}}\dd E\,a_C\,a_H\coth\frac{a_H}{2}\,j_A .
\label{eq:sA_bound}
\end{equation}
The last integral is non-negative. Indeed, $a\coth(a/2)$ increases with $a$ and, by Eq.~\eqref{eq:app_affinities}, $a_H>\delta\mu/T_H$ at the refrigerator energies, where $a_C>0$, and $a_H<\delta\mu/T_H$ at the dissipator energies, where $a_C<0$. In both cases $a_C\,a_H\coth(a_H/2)\ge a_C\,(\delta\mu/T_H)\coth(\delta\mu/2T_H)$, so the second term of Eq.~\eqref{eq:sA_bound} is bounded replaced by a term whose integral vanishes. Hence $S_A\ge2c_\star T_HQ_A$ and
\begin{equation}
Q_A^2=T_H\,Q_A\,\sigma_A\ \le\ \frac{S_A\,\sigma_A}{2c_\star}.
\label{eq:app_A}
\end{equation}

Combining Eqs.~\eqref{eq:app_B} and~\eqref{eq:app_A}, together with $\sqrt{S_A\sigma_A}+\sqrt{S_B\sigma_B}\le\sqrt{(S_A+S_B)(\sigma_A+\sigma_B)}$ (following from Cauchy-Schwarz or Jensen), we get
\begin{equation}
Q_{\bar{\mathcal P}}=Q_A+Q_B\ \le\ \sqrt{\frac{S_{\bar{\mathcal P}}\,\sigma_{\bar{\mathcal P}}}{2c_\star}},
\end{equation}
which, with Eq.~\eqref{eq:app_NXA}, proves Eq.~\eqref{eq:fridge_QH}. Without the cooling condition, the split is not possible: for $\kappa>1$ the refrigerator sector cannot compensate the dissipator sector, and the bound is lost, in agreement with Eq.~\eqref{eq:cstar_diss}.

The bound is tight. An energy filter at $E\to\mu_C^+$, with $\delta\mu=2z_\star T_H$, has $(a_H,a_C)\to(2z_\star,0)$, and its ratio is $z_\star y_{\rm EF}^{\min}(z_\star)=c_\star$ [Fig.~\ref{fig:devices}(a)].

\subsection{Proof of Eq.~(\ref{eq:app_support})}
\label{app:support_proof}

We prove that $a_Hy\ge c_\star[2+a_C\coth(a_H/2)]$ for $a_H>0$ and $a_C<a_H$. Let $s\equiv\tanh(a_H/2)\in(0,1)$ and $t\equiv\tanh(a_C/2)\in(-1,s)$. With $f_\alpha=[1-\tanh(a_\alpha/2)]/2$ one has $|g_I|=(s-t)/2$ and $g_{S,\rm th}=(2-s^2-t^2)/4$, so
\begin{equation*}
y=\frac{2-s^2-t^2}{2(s-t)}=y_{\rm EF}^{\min}\Big(\frac{a_H}{2}\Big)\Big(1+\frac ts\Big)+\frac{(1-s^2)\,t^2}{s^2(s-t)} ,
\end{equation*}
where $y_{\rm EF}^{\min}(a_H/2)=(2-s^2)/(2s)$ is the value of $y$ at $a_C=0$. With this parametrization, the quantity $\Delta$ in Eq.~\eqref{eq:app_support} becomes
\begin{align}
\frac{\Delta}{2}&=\frac{a_H y}{2}-c_\star\left(1+\frac{a_C}{2s}\right)\label{eq:Delta_1}\\
&=
\Big[\frac{a_H}{2}y_{\rm EF}^{\min}\Big(\frac{a_H}{2}\Big)-c_\star\Big]\Big(1+\frac ts\Big)\nonumber\\
&\quad+\frac{a_H}{2}\,\frac{(1-s^2)\,t^2}{s^2(s-t)}+\frac{c_\star}{s}\Big(t-\frac{a_C}{2}\Big).
\label{eq:Delta_2}
\end{align}
The square bracket is non-negative by the definition \eqref{eq:cstar} of $c_\star$, and the second term is non-negative. We show that the sum is non-negative in three cases, the first one covering the dissipator energies and the other two the refrigerator energies.

(i)~$a_C\le0$. Here $t=\tanh(a_C/2)\ge a_C/2$, so the third term of~\eqref{eq:Delta_2} is non-negative. If $t\ge-s$, the first term is non-negative, too. If $t<-s$, then $a_C/2<-s$ and the second term of Eq.~\eqref{eq:Delta_1} is negative, while its first term is positive.

(ii)~$a_C>0$ and $a_H\le4$.
We consider $\Delta$ as a function of $a_C$ at fixed $a_H$. Calculating the partial derivative we obtain
\begin{equation}
    \left(\frac{\partial\Delta}{\partial a_C}\right)_{a_H}=\frac{a_H}{2}h(t)-\frac{c_\star}{s},
\end{equation}
with
\begin{equation}
    h(t)=(1-t^2)\left(\frac12+\frac{1-s^2}{(s-t)^2}\right)\,.
\end{equation}
This function is not decreasing on the domain $0\le t< s\le\tanh 2$.
Indeed, $h'(t)=[2(1-s^2)(1-st)-t(s-t)^3]/(s-t)^3$, and with $u=t/s\in[0,1)$ and $1-u\le1-st$ one has $t(s-t)^3=s^4u(1-u)^3\le\frac{4}{27}s^4(1-st)$, so that the numerator is at least $(1-st)[2(1-s^2)-\frac4{27}s^4]>0$ for $s\le\tanh2$.
So, using $h(t)\ge h(0)$ and recalling the definition of $c_\star$, we have
\begin{equation}
    \left(\frac{\partial\Delta}{\partial a_C}\right)_{a_H}\ge\frac{a_H}{2}h(0)-\frac{c_\star}{s}=\frac{1}{s}\left[\frac{a_H}{2}y_{\mathrm{EF}}^{\mathrm{min}}\left(\frac{a_H}{2}\right)-c_\star\right]\ge 0
\end{equation}
Therefore,
\begin{equation}
    \Delta\ge\Delta|_{a_C=0}=a_Hy_{\mathrm{EF}}^{\mathrm{min}}\left(\frac{a_H}{2}\right)-2c_\star\ge 0\,.
\end{equation}
(iii)~$a_C>0$ and $a_H\ge4$. Here, we consider $\Delta$ as a function of $a_C$ at fixed $|x|$. Recalling $a_H=2|x|+a_C$, we obtain
\begin{equation}
\begin{split}
\left(\frac{\partial\Delta}{\partial a_C}\right)_{|x|}&=\coth|x|-\frac{c_\star}{s} +\frac{c_\star a_C(1-s^2)}{2s^2}\\
&+(s-t)\Big[\frac{a_H(s+t)}{4}-\frac12\Big].
\end{split}
\end{equation}
For $a_H\ge4$, one has $s\ge\tanh2\simeq0.964>c_\star$, so $\coth|x|>1>c_\star/s$, and $a_H(s+t)/4\ge s>1/2$. All terms are then non-negative and $\Delta$ increases with $a_C$ at fixed $|x|$. Decreasing $a_C$ at fixed $|x|$ thus decreases $\Delta$ until either $a_C=0$ or $a_H=4$ is reached. At $a_C=0$, $\Delta=a_Hy_{\rm EF}^{\min}(a_H/2)-2c_\star\ge0$ by the definition \eqref{eq:cstar} of $c_\star$; at $a_H=4$, $\Delta\ge0$ by case (ii). Hence $\Delta\ge0$ throughout case (iii).

\end{document}